\documentclass[reprint,superscriptaddress,amsmath,amssymb,amsfonts,aps,prl,floatfix]{revtex4-2}
\usepackage{times}
\usepackage{graphicx}
\usepackage{dcolumn}
\usepackage{bm}
\usepackage{soul}
\usepackage{ulem}
\usepackage[colorlinks=true, citecolor=blue, linkcolor=blue, urlcolor=blue,bookmarks=false]{hyperref}
\usepackage{bbold}
\DeclareMathAlphabet\mathbfcal{OMS}{cmsy}{b}{n}
\usepackage{wasysym}
\usepackage{amssymb}
\usepackage{amsmath}
\usepackage[usenames,dvipsnames]{xcolor}

\newcommand{\EK}[1]{\textcolor{brown}{#1}}

\begin{document}

\title{
Amplification and Entanglement From Quantum Fluctuations in a Quantum Hall Double Layer}

\author{Gal Shavit}
\affiliation{Department of Physics and Institute for Quantum Information and Matter, California Institute of Technology,
Pasadena, California 91125, USA}
\affiliation{Walter Burke Institute of Theoretical Physics, California Institute of Technology, Pasadena, California 91125, USA}
\affiliation{Department of Condensed Matter Physics,    Weizmann Institute of Science, Rehovot, Israel 7610001}

\author{Egor I. Kiselev}
\affiliation{Max-Planck-Institut für Physik komplexer Systeme, 01187 Dresden, Germany}
\author{Gil Refael}
\affiliation{Department of Physics and Institute for Quantum Information and Matter, California Institute of Technology,
Pasadena, California 91125, USA}
\begin{abstract}

Strongly interacting electron systems host a rich landscape of quantum phases, including magnetism, unconventional superconductivity, fractionalization, and correlation-driven symmetry breaking.
Quantum fluctuations within these phases, typically described in terms of collective many-body excitations, fundamentally shape the properties of the material.
Here, we show that quantum fluctuations in a prototypical correlated-electron system, namely the quantum Hall double layer, can provide a powerful resource for generating photonic entanglement in the THz regime.
We propose and analyze a device that, when driven by optically excited acoustic vibrations, may host parametric instabilities.
By coupling the device to a photonic waveguide, a quantum-limited amplifier may be implemented.
Moreover, we show that feeding a vacuum input into this amplifier generates a non-trivially entangled pairwise-squeezed vacuum state, which can serve as a resource for applications such as quantum teleportation.
Our results highlight the potential of correlated-electron materials and their intrinsic quantum fluctuations as resources for quantum science and technology, enabled by the controlled manipulation of emergent bosonic excitations.

\end{abstract}

\maketitle

{\bf \textit{Introduction.}}
The THz and millimeter-wave frequency ranges present many opportunities in quantum technology, possessing several potential advantages as compared to more mature microwave (1-10 GHz) devices~\cite{Tonouchi2007,Pechal2017,Anferov2025mmqubit}.
These include higher operating temperatures~\cite{Anferov2024qubit,Anferov2025mmqubit,Anferov2020fwm}, larger bandwidths~\cite{Nagatsuma2016,Akyildiz2014}, and a broader range for quantum sensing~\cite{Degen2017,Kutas2020}.
However, there exists a so-called THz quantum gap~\cite{THz_gap_https://doi.org/10.1515/nanoph-2023-0757,Tonouchi2007,Rogalski2011}:
crucial components such as quantum-limited parametric amplifiers~\cite{Caves1982,QAMP_RMP_RevModPhys.82.1155,CastellanosBeltran2008,Macklin2015,Aumentado2020,Esposito2021,Day2022} or entangled photon-pair sources~\cite{Kutas2020,Eichler2011,Flurin2012,Westig2017,Peugeot2021} are scarce and underexplored in this regime.
The reason is that THz frequencies lie above the low-loss operating range of many superconducting quantum circuits and below the interband transition energies of conventional semiconductors~\cite{Anferov2020fwm,Eichler2011,Tucker1985,Tinkham1996,Eom2012}.
Realizing strong, low-loss nonlinear response needed for quantum parametric devices in this regime is thus an ongoing challenge.

\begin{figure}
    \centering
    \includegraphics[width=1\linewidth]{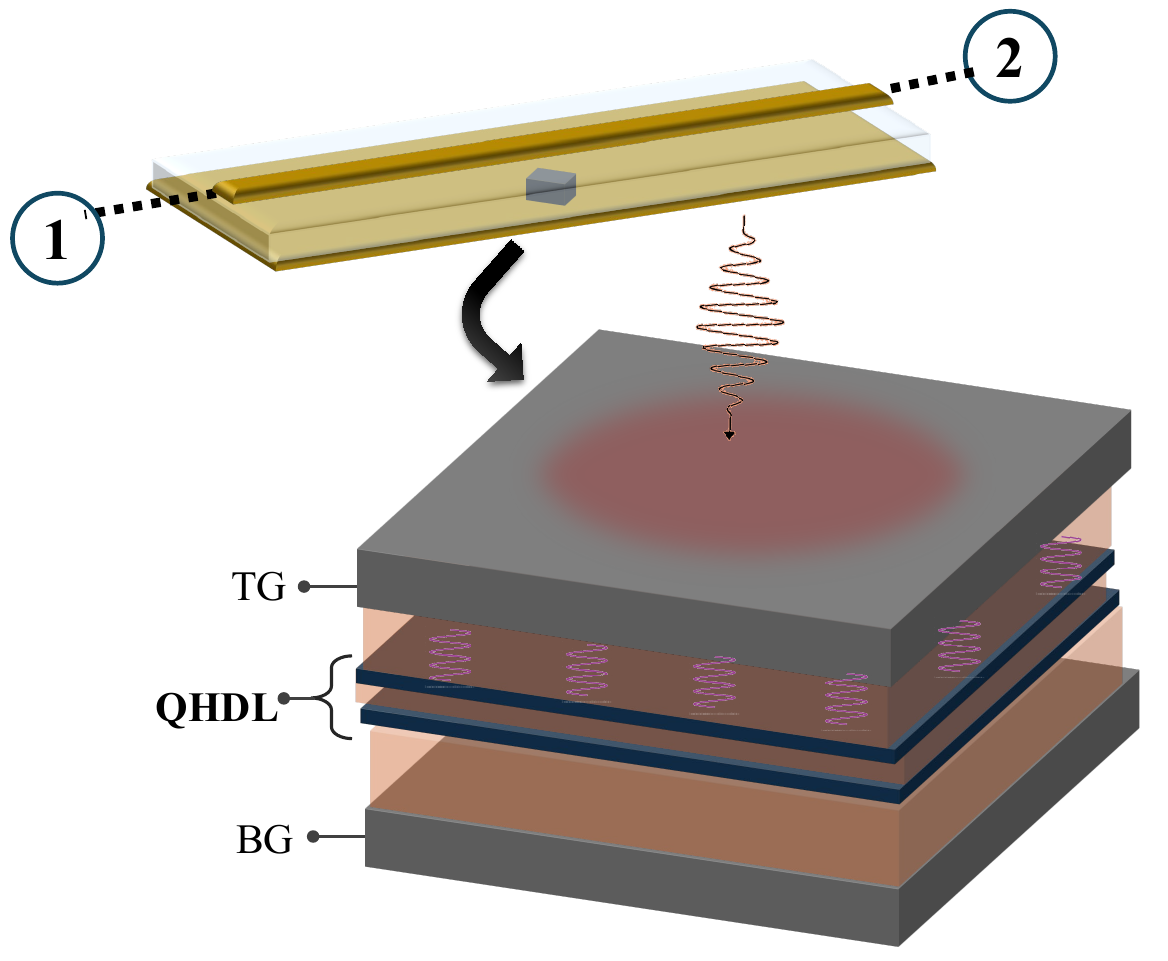}
    \caption{\textbf{Proposed device architecture.}
    Top:
    A microstrip transmission line connected to two ports at its ends is coupled to the driven quantum system (small black box).
    Bottom:
    Zoom-in of the driven system.
    Its core consists of two quantum Hall layers separated by a small spacer (orange).
    The characteristics of the system are electrostatically controlled by top and bottom graphite gates.
    A NIR pulse impinging from above excites the top graphite gate, relaxing through the launch of acoustic phonons (pink oscillations).
    The phononic oscillations periodically modulate the interlayer separation $d$, parametrically driving the system.}
    \label{fig:placeholder}
\end{figure}

Recent advances in strongly interacting van der Waals (vdW) materials~\cite{TBG1_CaoCorrelatedInsulator,TBG_2CaoUnconventionalSC,TBG3_EfetovAllIntegers,TBGdisplacement,TBG34goldhaber,KimTrilayerGrapheneSuperconductivity,Park2021StronglyCoupledSuperconductivityTrilayer,Park2022MATngFamily,matngYIRAN,TDBG1_Shen2020,TDBG2_Cao2020,TDBG3_Liu2020,Quasicrystal_Uri2023,TMD_kinfai0Li2021,mote2_fci_Park2023,TMD_VP_KINFAI_Zeng2023,twse2Cornell_Xia2025,twse2Dean_Guo2025,nbse2_Xi2016,wte2_mit,wte2_cobden,Enslin_tdbg_excitonic_doi:10.1126/science.abc3534,ZhouYoungBLGZeeman,RTGsuperconductivityZhou2021,nadj_ISOC_BBGBLGZhang2023,BBG_electronside_li2024tunable,Nadj_zhang2024twistprogrammablesuperconductivityspinorbitcoupled,young_nadj_BBG_RTG_SC,Young_patterson2024superconductivityspincantingspinorbit,FCI_penta_longju_Lu2024,fci_hexa_chinese,Bernalfqh1_Zibrov2017,bernalfqh2_doi:10.1126/science.aao2521,bernalfci3_doi:10.1126/science.aan8458,bernalfqh4_junzhu_PhysRevX.12.031019}
may offer a promising route toward addressing this gap.
Specifically, we propose that a graphene-based prototypical correlated electron system, namely the quantum Hall double-layer (QHDL), can be engineered to function as a quantum-limited parametric amplifier and a source of entangled photons, see Fig.~\ref{fig:placeholder}.
The nonlinearity in our setup originates from a tunable collective excitation at $\sim0.2$ THz, parametrically driven by out-of-plane vibrations of the device, which are optically excited.

We analyze the susceptibility of the device to this driving, and show how linear coupling of the collective excitations to a proximate transmission line amplifies incoming photons.
In the absence of incoming photons, the parametric pump is shown to be efficiently squeezing the photonic vacuum, by a process of parametric down-conversion of the collective mode into entangled photon pairs.
We quantify the amplification gain, show how it can be measured, and demonstrate that close to resonant driving photonic-entanglement figures of merit~\cite{Negativity_CV_Adesso_2007,CV_quantum_info_RevModPhys.77.513} (relating to the utility of the squeezed-vacuum state) are maximized.

{\bf \textit{Setup and model.}}
We consider a quantum Hall double layer (QHDL), where the top and bottom layers are at half-integer filling factors~\cite{eisensteinreviewannurev:/content/journals/10.1146/annurev-conmatphys-031113-133832}, separated by a distance $d$.
The system is coupled to a photonic waveguide with degrees of freedom described by $H_b$, and the coupling Hamiltonian is $H_{\rm int}$.
The total Hamiltonian is thus
\begin{equation}
    H=H_{\rm sys}\left(t\right) + H_b +H_{\rm int},\label{eq:Hgeneral}
\end{equation}
where $H_{\rm sys}\left(t\right)$ describes the QHDL system, whose parameters may be time-dependent.

Coulomb interactions drive the electronic state of the QHDL towards a layer-coherent ground state~\cite{QHbilayerMacdonald,QHbilayerZhang}, denoted as $|\Psi_0\rangle$, assumed to be a Slater determinant within the Hartree-Fock approximation.
Assigning the Pauli matrices $\tau^i$ to the layer degree of freedom, the ordered state is characterized by the density matrix
\begin{equation}
    P_{\mu\nu}=\left\langle\Psi_0\left|\psi^\dagger_{{\bf k}\nu}\psi_{{\bf k}\mu}\right|\Psi_0\right\rangle=\frac{1}{2}\left(\delta_{\mu\nu}+\tau^x_{\mu\nu}\right),\label{eq:Psi0densitymatrix}
\end{equation}
where $\psi_{{\bf k}\mu}$ is an electronic annihilation operator in layer $\mu$ and momentum $\bf k$ projected to the active Landau level.
The interlayer coherence is manifested by the finite expectation value of $\tau^x$, the effective order parameter, which is favored in the presence of interlayer tunneling $J$, or spontaneously chosen out of the $\tau^{x/y}$ plane in its absence.

We follow a prescribed time-dependent Hartree-Fock analysis to extract the physics of collective excitations~\cite{TBGsoftmodes,magnongeometrydassarma,TBGskyrmion,shavit2026parametricinstabilitiescorrelatedquantum}.
The procedure essentially projects the QHDL Hamiltonian to the low-lying Hilbert space of fluctuations around $|\Psi_0\rangle$.
We obtain the large-wavelength theory
$H_{\rm sys}\approx\int d^2{\bf x}{\cal H}_{\rm eff}$, with the Hamiltonian density~\cite{SM}
\begin{equation}
    {\cal H}_{\rm eff}=\frac{\rho_{+}}{2}\left|\ell_{B}\nabla\boldsymbol{\varphi}\right|^{2}+\frac{\rho_{-}}{2}\left|\ell_{B}\nabla\boldsymbol{\pi}\right|^{2}+E_{Z}\boldsymbol{\varphi}^{2}+\frac{J}{2}\left(\boldsymbol{\varphi}^{2}+\boldsymbol{\pi}^{2}\right).
    \label{eq:Heff}
\end{equation}
Here $\boldsymbol{\varphi},\boldsymbol{\pi}$ are canonically conjugate quantum fields, $ \left[\boldsymbol{\varphi}\left({\bf x}\right),\boldsymbol{\pi}\left({\bf x'}\right)\right]=i\delta\left({\bf x-x'}\right)$.
Physically, $\ell_B\boldsymbol{\varphi}$ ($\ell_B\boldsymbol{\pi}$) corresponds to the small fluctuations of the order parameter in the $\tau^z$ ($\tau^y$) direction , where $\ell_B$ is the magnetic length.
The stiffness parameters $\rho_+$ and $\rho_-$ are derived from the intralayer and interlayer Coulomb repulsion, respectively, and $E_Z$ is the Hartree-Fock energetical advantage of the interlayer-coherent manifold compared to the layer-polarized one.

We diagonalize $H_{\rm sys}$ with open boundary conditions, such that
$H_{\rm sys}\approx\sum_{\boldsymbol{\kappa}} {\cal E}_{\boldsymbol{\kappa}}\left(a^\dagger_{\boldsymbol{\kappa}}a_{\boldsymbol{\kappa}}+\frac{1}{2}\right)$, where $a_{\boldsymbol{\kappa}}$ is a bosonic annihilation operator, and $\boldsymbol{\kappa}$ is the mode-number.
Henceforth, we will be mainly concerned with the uniform ${\boldsymbol{\kappa}}=0$ mode.
We define 
$a\equiv a_{\boldsymbol{0}}=\frac{1}{\sqrt{2A}}\int d^2{\bf x}\left(\alpha^{-1}\boldsymbol{\varphi}+i\alpha\boldsymbol{\pi}\right)$, 
where
\begin{equation}
    \alpha=\left(\frac{J}{2E_Z+J}\right)^{1/4},\label{eq:alpha}
\end{equation}
which relates the collective mode quadratures  $\boldsymbol{\varphi}$ and $\boldsymbol{\pi}$ to the $a$ bosonic eigenmodes.
The corresponding energy of this mode is ${\cal E}_{\boldsymbol{0}}=\sqrt{J\left(2E_Z+J\right)}$, which we estimate to roughly fall in the $O\left(0.5-1\,\,{\rm meV}\right)$ range for graphene-based QHDLs~\cite{SM}. 

{\bf \textit{Phononic driving.}}
We now consider time-periodic pumping of $H_{\rm sys}$ induced by acoustic layer-breathing phonon modes in the $\sim{O}\left(100\,{\rm GHz}-1\,{\rm THz}\right)$ frequency range.
These phonon\EK{s} may be excited by a near-infrared (NIR) pump illuminating a top-gate graphite electrode~\cite{THz_phonon_nature_Yoon2024,THz_phonon_moire_Li2024}.
The phononic vibrations modulate the interlayer distance, which consequently imbues $E_Z$ and $J$ with a periodic time-dependence (the approximate dependence of these parameters on $d$ is discussed in the SM~\cite{SM}).

In turn, the Hamiltonian time-dependence may be approximated in the small-amplitude modulation limit as a sum of oscillating two-boson terms,
\begin{equation}
     H_{\rm sys}\left(t\right)\approx H_{\rm sys}\left(0\right)+\sum_{\boldsymbol{\kappa}}\frac{A_{\boldsymbol{\kappa}}\left(t\right)}{2}\left(a_{\boldsymbol{\kappa}}^2+{\rm h.c.}\right),\label{eq:pardriving}
\end{equation}
where $A_{\boldsymbol{\kappa}}\left(t\right)=\bar{A}_{\boldsymbol{\kappa}}\cos\left(\Omega t+\phi\right)$, with $\Omega$ and $\phi$ the frequency and phase of the layer-separation driving, respectively.
In the absence of the coupling to the photonic bath modes, $H_{\rm int}=0$, the driving term in Eq.~\eqref{eq:pardriving} may trigger parametric instabilities in modes whose energy is resonant with half the driving frequency, i.e., ${\cal E}_{\boldsymbol{\kappa}}\approx\Omega/2$.
For the coupled system, the two-boson parametric driving induced by this modulation will be exploited to bring about amplification of incoming waves impinging on the QHDL system, as well as to generate robust entanglement in the bosonic bath modes.

We focus primarily on the in the ${\boldsymbol{\kappa}}=0$ mode (see the discussion in the next paragraph), for which we can estimate the strength of the parametric driving term
\begin{equation}
    \bar{A}_{\boldsymbol{0}} / {\cal E}_{\boldsymbol{0}} = \Delta d\cdot \frac{\partial}{\partial d}\log\alpha,\label{eq:zlogalpha}
\end{equation}
where $\Delta d$ is the induced modulation amplitude of the interlayer distance $d$.
From our analysis of the electronic microscopic model, we find that
$\left|\partial_d\log\alpha\right|\approx\frac{2+d/\xi}{4d}$ is a reasonable approximation, where $\xi\approx0.17$ nm is the decay length scale associated with interlayer electronic tunneling~\cite{SM}.
Taken together with Eq.~\eqref{eq:zlogalpha}, it is evident that even a modest interlayer-distance modulation of fractions of an angstrom may readily induce a driving term $\bar{A}_{\boldsymbol{0}} \sim 0.1{\cal E}_{\boldsymbol{0}}\sim (0.05--0.1meV)$ for $d$ in the $\sim1-2$ nm range.

{\bf \textit{Amplification of waveguide photons.}}
For the sake of concreteness, we consider the geometry shown in Fig.~\ref{fig:placeholder}: The QHDL is placed in close proximity to a microstrip transmission line, such that the electric field lines which run vertically from the microstrip line to the ground plane couple to interlayer dipole moments in the QHDL system.
The resulting coupling between the system and the waveguide is therefore capacitive.
Furthermore, due to the small size of the QHDL in terms of the wavelength of amplified and generated photons involved, we will neglect the sub-leading coupling to spatially non-uniform ${\boldsymbol{\kappa}}\neq0$ modes.
As such, the photons in our analysis will only effectively couple to the $\varphi_{\boldsymbol{0}}$ quadrature of the collective fluctuations~\footnote{We neglect here the inductive coupling due to excited currents in the QHDL.
These currents represent gradients of the $\boldsymbol{\pi}$ quadrature, and thus do not contribute to the dominant $\boldsymbol{\kappa}=0$ mode of interest.
The consequences of sub-leading coupling to multiple cavity modes in the QHDL can, however, be studied within our framework~\cite{SM}}.

Following a standard quantization procedure of the photonic modes in the transmission line~\cite{IO_Q_network_theory_yurke_PhysRevA.29.1419,IntrotoQED_TransmissionLineQuantizationhttps://doi.org/10.1002/cta.2359}, one may readily obtain the Hamiltonian of the transmission line in the absence of coupling to the system, $H_b=\sum_k \hbar\omega_k\left(\hat{b}_k^\dagger\hat{b}_k+\frac{1}{2}\right)$, where $\hat{b}_k$ is a bosonic annihilation operator, and $\omega_k$ is the frequency of the corresponding mode.
Next, by expressing the voltage operator at the location of the QHDL as
$\hat{V}\left(x=0\right)=\frac{1}{\sqrt{L}}\sum_{k}\sqrt{\frac{Z_{0}v_{g}\hbar\omega_{k}}{2}}\left(\hat{b}_{k}+\hat{b}_{k}^{\dagger}\right)$~\cite{QAMP_RMP_RevModPhys.82.1155} 
($L$, $Z_0$, and $v_g$ are the length, characteristic impedance, and group velocity of the transmission line, respectively), we arrive at the following form of the interaction Hamiltonian (see SM for details~\cite{SM})
\begin{equation}
    H_{\rm int}
    \approx \sum_{k}\lambda_{k}
    \hat{b}_{k}^{\dagger}a+{\rm h.c.}
\end{equation}

Finally, upon employing the Markov approximation, treating the transmission line modes as the large bath with respect to the QHDL system, we group the $k>0$ ($k<0$) modes into right (left) moving input and output modes~\cite{IO_cavities_yurke_PhysRevA.29.408,IO_Q_network_theory_yurke_PhysRevA.29.1419,QAMP_RMP_RevModPhys.82.1155}.
The approximate coupling $\gamma$ to these modes may be extracted from the Fermi golden rule, which in the present case of capacitive coupling between the transmission line and a fluctuating dipole moment, has the functional dependence~\cite{SM},
\begin{equation}
    \gamma \approx
    \pi\frac{Z_{0}}{R_{Q}}\left(\frac{d}{h_{{\rm TL}}}\right)^{2}\alpha^{2}{\cal E}_{\boldsymbol{0}},
\end{equation}
where $R_Q=h/e^2$ is the quantum of resistance, and $h_{\rm TL}$ is the transmission line height.

Having established and quantified the coupling of the uniform collective mode $a$ to the transmission photonic modes, we proceed by studying the scattering properties of modes impinging on the driven cavity.
Generalizing, we assume there exist $M$ ports in this device, with coupling strength $\sqrt{\gamma_i}$ to the bath modes in the $i$ port.
In the standard Markovian limit, the input photonic modes
${\bf b}^{\rm in}=\left(b_1^{\rm in},...,b_M^{\rm in}\right)^T$
enter the equation of motion as,
\begin{equation}
    \frac{d}{dt}a = i\left[H_{\rm sys}\left(t\right),a\right]-\Gamma a - \hat{\bf g} {\bf b}^{\rm in},\label{eq:eom_a_bin}
\end{equation}
where $\hat{\bf g}=\left(\sqrt{\gamma_1},...,\sqrt{\gamma_M}\right)$.
The damping of the $a$-mode is represented by $\Gamma$.
In the absence of intrinsic dissipation (henceforth assumed unless stated otherwise),
damping by the photon coupling is
$\Gamma=\frac{1}{2}\hat{\bf g}\hat{\bf g}^T$. 
The output modes are given by input-output theory~\cite{IO_cavities_yurke_PhysRevA.29.408,IO_Q_network_theory_yurke_PhysRevA.29.1419,QAMP_RMP_RevModPhys.82.1155},
\begin{equation}
    {\bf b}^{\rm out}={\bf b}^{\rm in}+\hat{\bf g}^T a.\label{eq:bout_bin}
\end{equation}

\begin{figure}
    \centering
    \includegraphics[width=1\linewidth]{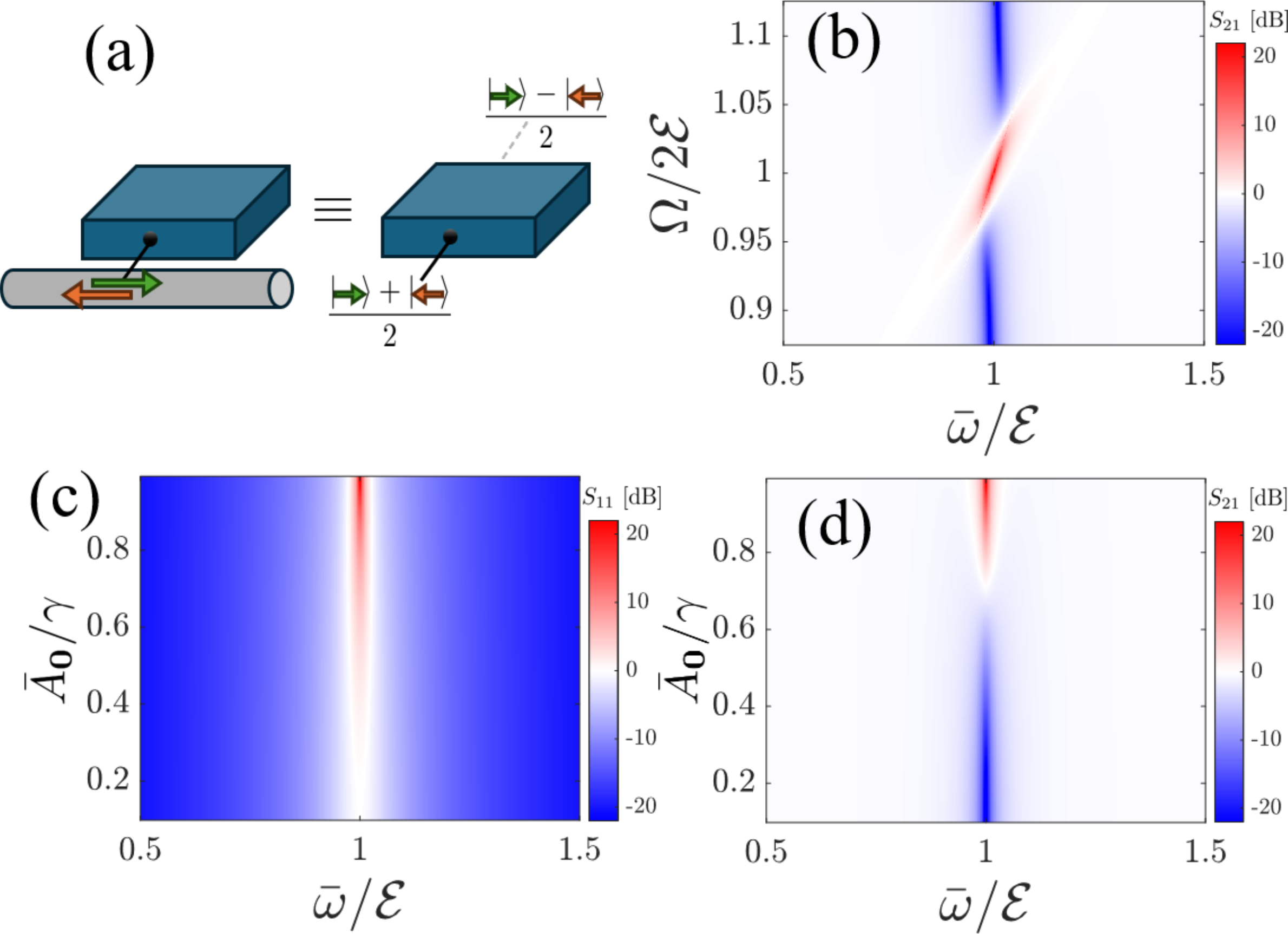}
    \caption{\textbf{Probing the pumped QHDL system and amplification.} 
    (a)
    The system is coupled to both left and right moving photons in the nearby waveguide.
    This effectively translates to coupling to one port comprised of the in-phase superposition of right- and left-movers impinging on the system, whereas the out-of-phase combination effectively decouples.
    (b) 
    The power transmission coefficient (in dB) of a probe signal at frequency $\bar\omega$ impinging on the system from one side, as a function of the driving frequency $\Omega$.
    The parametric resonant condition is $\Omega=2{\cal E}_{\boldsymbol{0}}$. Here $\bar{A}_{\boldsymbol{0}}=0.95\gamma$.
    (c) Reflection and (d) transmission coefficients as a function of the driving amplitude below threshold ($\bar{A}_{\boldsymbol{0}}\leq\gamma$) at the resonant driving frequency.
    In (b)--(d) we set $\gamma=0.05{\cal E}_{\boldsymbol{0}}$, $\sigma=0.01\gamma$.}
    \label{fig:s11s21}
\end{figure}

In the geometry of interest, where the system is side-coupled to a single transmission line, the appropriate description consists of two ports: one for right-moving photons ($R$) and one for left movers ($L$).
We set the couplings strength as identical as physically expected, $\sqrt{\gamma_{R/L}}\equiv{\sqrt{\gamma}}$, and define symmetric and antisymmetric combinations $b\equiv\left(b_R+b_L\right)/\sqrt(2)$, $\bar{b}\equiv\left(b_R-b_L\right)/\sqrt(2)$.
It can be readily shown that only the former couples to the cavity mode with coupling strength $\sqrt{2\gamma}$, whereas the latter completely decouples, as illustrated in Fig.~\ref{fig:s11s21}(a).

After employing the Fourier transform,
$b\left(t\right)=\int dte^{-i\omega t}b_{\omega}$,
and integrating out the $a$-mode from Eqs.~\eqref{eq:eom_a_bin}--\eqref{eq:bout_bin},
we recover the scattering relation
\begin{equation}
    b_{\omega}^{{\rm out}}=S\left(\omega\right)b_{\omega}^{{\rm in}}+Q\left(\omega\right)b_{\Omega-\omega}^{{\rm in}\dagger},
\end{equation}
where
\begin{equation}
    \begin{pmatrix}S\\
Q
\end{pmatrix}=\frac{1}{D}\begin{pmatrix}\left|z\right|^{2}+\left(\gamma-i\delta_{\omega}\right)\left(\gamma-i\delta_{\Omega-\omega}\right)\\
2\gamma z
\end{pmatrix},
\end{equation}
with $ D\left(\omega\right)=\left|z\right|^{2}-\left(\gamma+i\delta_{\omega}\right)\left(\gamma-i\delta_{\Omega-\omega}\right)$, $\delta_{\omega}={\cal E}_{\boldsymbol{0}}-\omega$, and
$z=\bar{A}_{\boldsymbol{0}}e^{i\phi}$.
Notice $Q\left(\Omega-\omega\right)=Q^*\left(\omega\right)$.

Considering an input state characterized solely by diagonal photon occupations $n_\omega^{\rm in}=\left\langle b_\omega^{\rm in \dagger} b^{\rm in}_\omega\right\rangle$, the output photon number is
\begin{equation}
    n_{\omega}^{{\rm out}}	={\cal G}\left(\omega\right)n_{\omega}^{{\rm in}}+{\cal N}\left(\omega\right)\left(1+n_{\Omega-\omega}^{{\rm in}}\right),\label{eq:nout_Gain_noise}
\end{equation}
with the gain ${\cal G}=\left|S\right|^2$ and noise terms ${\cal N}=\left|Q\right|^2$.
Notice that the resulting amplification of the input signal has a quantum-limited noise contribution, i.e., ${\cal G}={\cal N}+1$~\footnote{We note that this is not necessarily the case when considering finite intrinsic device dissipation, see SM~\cite{SM}}.

In a typical experiment, one probes the driven system by sending in a probe single from one side, recording the transmission (which we dub $S_{21}$) and reflection ($S_{11}$) coefficients.
Their relation to the quantities $S,Q$ above is elaborated upon in the SM~\cite{SM}.

In Fig.~\ref{fig:s11s21}(b) we plot the corresponding transmission on a logarithmic scale as a function of probe frequency $\bar{\omega}$ and drive frequency.
Near the parametric resonance, $\Omega\approx 2{\cal E}_{\boldsymbol{0}}$ signal amplification exceeding 20 dB is recovered with the chosen set of parameters.
In Fig.~\ref{fig:s11s21}(c)--(d) we plot the reflection and transmission at the parametric resonance as a function of the driving amplitude $\bar{A}_{\boldsymbol{0}}$.
As expected, the amplification diverges as one approaches the threshold value $\bar{A}_{\boldsymbol{0}}\to\gamma$.
The divergence can be traced back to the analytic expression for the gain at resonant driving, ${\cal G}\left({\cal E}_{\boldsymbol{0}}\right)_{\Omega\to 2{\cal E}_{\boldsymbol{0}}}=\left(\frac{\gamma^2+\left|z\right|^2}{\gamma^2-\left|z\right|^2}\right)^2$.

\begin{figure}
    \centering
    \includegraphics[width=1.02\linewidth]{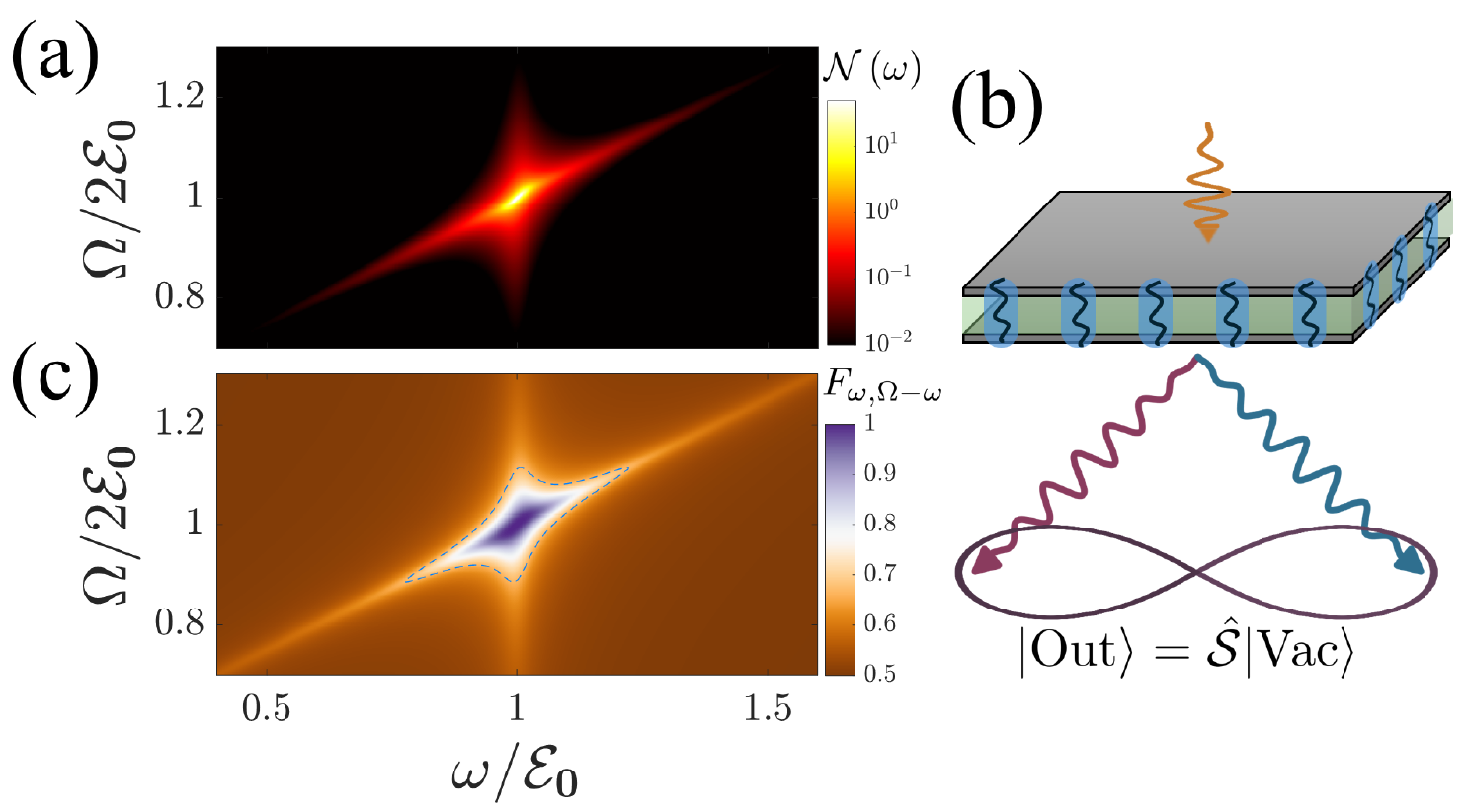}
    \caption{\textbf{Entanglement generation from electronic correlations.}
    (a)
    Generated output photon number with a vacuum input state.
    The vertical axis is the driving frequency.
    Notice the logarithmic scale.
    (b)
    Schematic summary of the entanglement generating process:
    A coherent phonon mode drives the correlated bilayer, parametrically exciting collective modes.
    Subsequently, through a coupling to the photonic waveguide, these modes are transmuted into entangled photon pairs, resulting in a squeezed vacuum output state.
    (c)
    Frequency-resolved entanglement fidelity [Eqs.~\eqref{eq:negativitydef}--\eqref{eq:fidelitydef}].
    It is most pronounced in mode pairs that are more efficiently squeezed, i.e., whose frequencies sum up to $\Omega$.
    The dashed blue line demarcates $F_{\omega,\Omega-\omega}\geq 2/3$.
    In (a), (c) $\gamma=0.03{\cal E}_{\boldsymbol{0}}$, $\bar{A}_{\boldsymbol{0}}=0.9\gamma$.
    }
    \label{fig:squeezedvacuumentanglement}
\end{figure}

{\bf \textit{Generation of photonic entanglement.}}
Next, let us consider a particularly intriguing possibility: periodic driving of the device in the absence of input photons, i.e., \textit{a vacuum input state}.
In that case the quantity ${\cal N}\left(\omega\right)$ entails precisely the output photon number at frequencies $\omega$ and (due to the aforementioned property of $Q$) $\Omega-\omega$.
This mode of operation of the device transforms the $\Omega$ periodic drive into pairs of photons whose frequency sums up to that of the drive.
It is easily verifiable that $\cal N$ peaks at $\omega={\cal E}_{\boldsymbol{0}},\Omega-{\cal E}_{\boldsymbol{0}}$, where the conversion process is most efficient, see Fig.~\ref{fig:squeezedvacuumentanglement}(a).
Here, a $\Omega$-boson is parametrically down-converted to a ``cavity'' ${\cal E}_{\boldsymbol{0}}$ mode and its complementary idler.

Importantly, the mode pairs exhibit correlations that go beyond their individual occupation numbers.
Consider the anomalous output correlation (with vacuum input),
\begin{equation}
    \left|\left\langle b_{\omega}^{{\rm out}}b_{\Omega-\omega}^{{\rm out}} \right \rangle_{\rm vac}\right|^2
    ={\cal N}\left(\omega\right){\cal G}\left(\omega\right)
    ={\cal N}\left(\omega\right)\left[{\cal N}\left(\omega\right)+1\right].\label{eq:correaltionssqueezing}
\end{equation}
We note that the above relation is exact only in the limit of zero intrinsic dissipation in the QHDL system, which may deteriorate the purity of the photonic output state.
As demonstrated in the SM, Eq.~\eqref{eq:correaltionssqueezing} implies that the output state of the bath photons $|{\rm Out}\rangle$ is a pairwise-squeezed vacuum state of the down converted photons~\cite{SM},
\begin{equation}
    |{\rm Out}\rangle =\left[\prod_\omega 
    {\cal G}\left(\omega\right)^{-\frac{1}{4}}
    e^{\frac{1}{2}
    \frac{Q\left(\omega\right)}{S\left(\omega\right)}
    b_\omega ^\dagger b_{\Omega-\omega}^\dagger}
    \right]|{\rm Vac}\rangle,\label{eq:Main_outputstate}
\end{equation}
where $|{\rm Vac}\rangle$ is the vacuum of $b$-photons, i.e., $b_\omega|{\rm Vac}\rangle=0$ for any $\omega$.

The form of Eq.~\eqref{eq:Main_outputstate} strongly hints at the bipartite entanglement between the photonic modes $\left[\omega,\Omega-\omega\right]$, see Fig.~\ref{fig:squeezedvacuumentanglement}(b).
A useful quantitative measure of the entanglement of the pairwise-squeezed vacuum state is the so-called \textit{logarithmic negativity}~\cite{Vidal_entanglement_negativity_OG_PhysRevA.65.032314,Negativity_CV_Adesso_2007}.
It originates in the separability criterion for bipartite density matrices introduced in Ref.~\cite{Peres_Seperability_PhysRevLett.77.1413}, which examines the non-positivity of the partially-transposed density matrix.
Negativity is an entanglement monotone, which among other things bounds the distillable entanglement of the mode pair from above~\cite{Vidal_entanglement_negativity_OG_PhysRevA.65.032314}.
In the context of our device of interest, the logarithmic negativity may be expressed as
\begin{equation}
    E_N = \sum_\omega E_N\left(\omega\right),
    \,\,\,\,\,
    E_N\left(\omega\right) = \log_2 \left\Vert \rho_{\omega,\Omega-\omega} ^{T\left\{\Omega-\omega\right\}} \right\Vert.\label{eq:negativitydef}
\end{equation}
Here, we refer to $E_N\left(\omega\right)$ as the frequency-resolved log-negativity, $\rho_{\omega,\Omega-\omega}$ is the density matrix of the output state in the $\left[\omega,\Omega-\omega\right]$ subspace, $\rho_{i,j}^{T\left\{j\right\}}$ is the partial transpose with respect to the $j$-mode, and $\left\Vert\rho\right\Vert={\rm Tr}\sqrt{\rho^\dagger \rho}$ is the trace norm.
A straightforward calculation yields the expression
\begin{equation}
    E_N\left(\omega\right)=\frac{2}{\log2} \tanh^{-1}\left|\frac{Q\left(\omega\right)}{S\left(\omega\right)}\right|.
\end{equation}
It is easily verifiable that $E_N$, similarly to $\cal N$, peaks at ${\cal E}_{\boldsymbol{0}}$ and its complementary $\Omega-{\cal E}_{\boldsymbol{0}}$ at a given drive frequency.
Moreover, parametrically resonant driving results in the maximal negativity
$E_N\left({\cal E}_{\boldsymbol{0}}\right)=2\log_2\frac{\gamma+\left|z\right|}{\gamma-\left|z\right|}$.

The entanglement within this squeezed vacuum output may be used as a resource for reliable quantum teleportation~\cite{Kimble_teleportation_PhysRevLett.80.869}.
Importantly, $E_N\left(\omega\right)$ can be related to the teleportation fidelity $F_{\omega,\Omega-\omega}$ which can be achieved in a continuous-variable teleportation protocol~\cite{teleportation_criteria_Braunstein01022000,CV_quantum_info_RevModPhys.77.513,GauusionQuantumInfoRevModPhys.84.621}
\begin{equation}
    F_{\omega,\Omega-\omega}=\frac{1}{1+e^{-E_N\left(\omega\right)}}.\label{eq:fidelitydef}
\end{equation}
Notice that the 
relationship between logarithmic negativity and teleportation fidelity is monotonic and sigmoidal, such that the negativity is an excellent proxy for the usefulness of the output state in the context of teleportation.
We plot the fidelity in Fig.~\ref{fig:squeezedvacuumentanglement}(b).

{\bf \textit{Outlook.}}
In this work, we have shown how a strongly interacting electron system, namely a QHDL, can be utilized for quantum-limited amplification and entanglement generation.
The key component in our proposed scheme is the parametric driving of the collective excitations in the QHDL.
Here, the driving is facilitated by modulation of the interlayer distance through optical excitation of out-of-plane phonons in the encapsulating stack.
In turn, the interlayer distance controls the energetics of interlayer charge fluctuations, and therefore modulates the many-body ground-state hierarchy (e.g., $\tau^z$ vs. $\tau^x$ order).
This directly translates the quantum fluctuations around the interlayer-coherent phase into effective time-periodic two-boson terms~\cite{shavit2026parametricinstabilitiescorrelatedquantum}.

The generated boson pairs then couple linearly to photonic modes in a proximal waveguide, thereby enabling the amplification of incoming waves impinging on the QHDL location.
In the absence of such photonic excitations, the linear coupling converts the bosonic pairs into entangled photons.
As a result, the vacuum input state becomes squeezed, to a degree that depends on the strength of the periodic drive, as well as its detuning from parametric resonance.

Our proposed setup introduces a new paradigm for quantum cavities based on correlated-electron systems. 
Rather than relying on confined electromagnetic modes, these cavities exploit collective bosonic excitations of the underlying many-body system, whose properties can be actively manipulated.
For example, the principal mode to which the waveguide couples to may be tuned  in frequency by the application of a weak in-plane magnetic field~\cite{QHDL_Goldstone_PhysRevLett.84.5808,QHDL_dispersion_PhysRevLett.87.036803}, allowing flexible operation of the device.
Tuning of various microscopic parameters changes the properties of the collective excitations, as well as their susceptibility to parametric driving.

The correlated-electron cavity may also exhibit additional nonlinearities, intrinsic to the nature of the effective bosons:
The collective modes cannot be excited indefinitely, as sufficiently strong excitation would destabilize the underlying many-body state.
The non-linearities of the full Hamiltonian are thus inescapable and crucial when, e.g., driving above threshold ($\left|z\right|>\gamma$).
Finally, several issues remain to be explored, including coupling to multiple collective excitations, or intrinsic dissipation inside the cavity (due to, e.g., phonons).
The framework developed here, however, can readily account for these additional complications~\cite{SM}.

The device architecture proposed here can be readily generalized beyond the QHDL. 
At its core, the scheme requires three ingredients: (i) a correlated-electron material hosting collective bosonic excitations above its ground state, (ii) an efficient mechanism for parametrically driving these excitations, and (iii) coupling to an external quantum channel.
The vast landscape of tunable strongly interacting vdW materials
hints at enormous untapped potential for exploiting their unique properties for use in quantum technology, an intriguing subject of future work.

The relevant operating frequencies, for both the proposed device and for other architectures based on correlated-electron physics, are on the order of $0.1$ THz.
This fact makes their utilization for quantum-limited amplification and entanglement generation particularly appealing as the push for THz-operated quantum technology increases~\cite{THZ_TECHNOLOGY_989974,THz_gap_https://doi.org/10.1515/nanoph-2023-0757,THZ_TECH_NATURE_PHOTTonouchi2007,mmwaveguids_lenschen2025dielectricwaveguidesetuptested}, citing greater robustness against thermal noise, higher bandwidth, and previously unexplored detection frequencies~\cite{THz_SCqubits_over_20ghzPRXQuantum.5.030347,thz_mm_wave_superconducting_qubit_PRXQuantum.6.020336,THz_Darkmatter_rangeLentz_2026,THz_sattelite_entanglement8761168,THz_JPA_over_20ghz}.
One promising advantage of employing correlated-electron effective cavities as quantum resources is their favorable size.
Whereas emerging THz components are typically in the $\sim$mm range~\cite{THz_paramp_too_big_wang2026kbandkineticinductanceparametric,THz_entangles_optical_fur2026entanglementopticalemittersmediated}, devices such as the one proposed here are approximately $\sim10$ $\mu$m in size.

\begin{acknowledgments}
GS acknowledges support from the Walter Burke Institute for Theoretical Physics at Caltech, from the Yad Hanadiv Foundation through the Rothschild fellowship, and support by a research grant from the Center for New Scientists at the Weizmann Institute of Science. This work was performed in part at the Aspen Center for Physics, which is supported by National Science Foundation grant PHY-2210452.  
EK acknowledges support from the Horizon Europe Marie Skodowska-Curie Action program under Grant Agreement 101155351.
\end{acknowledgments}

\bibliographystyle{aapmrev4-2}
\bibliography{refSqueezer}

\pagebreak
\begin{widetext}

\global\long\def\thesection{S.\Alph{section}}%
 \setcounter{figure}{0} 
\global\long\def\thefigure{S\arabic{figure}}%
 \setcounter{equation}{0} 
\global\long\def\theequation{S\arabic{equation}}%
\section*{Supplemental Material for ``Amplification and Entanglement From Quantum Fluctuations in a Quantum Hall Double Layer''}

\setcounter{section}{0} \renewcommand{\thesection}{S.\arabic{section}} 
\setcounter{figure}{0} \renewcommand{\thefigure}{S\arabic{figure}} 
\setcounter{equation}{0} \renewcommand{\theequation}{S\arabic{equation}}










\section{Low-energy description of the quantum Hall double layer}

While we consider the quantum Hall double layer as a concrete example throughout, it is instructive to generalize our treatment to a generic flat-band system, where interactions drive the formation of an interlayer excitonic condensate.
The Coulombic interactions take the form of
\begin{equation}
    H_{C}=\frac{1}{2A}\sum_{{\bf qkk'}}U_{{\bf q}}c_{{\bf k'-q}}^{\dagger}c_{{\bf k'}}c_{{\bf k+q}}^{\dagger}c_{{\bf k}}+\frac{1}{2A}\sum_{{\bf qkk'}}V_{{\bf q}}c_{{\bf k'-q}}^{\dagger}\tau^z c_{{\bf k'}}c_{{\bf k+q}}^{\dagger}\tau^z c_{{\bf k}}.
\end{equation}
Here, $c_{\bf k}$ is a spinor of electronic annihilation operators (with band, layer, and spin indices, etc.), $A$ is the area of the system, $\tau^i$ are Pauli operators in the layer-isospin Hilbert space, and the interaction amplitudes are
\begin{equation}
    U_{\bf q} = v_{\bf q}\frac{1+e^{-\left|{\bf q}\right|d}}{2},
    \,\,\,\,\,\,
    V_{\bf q} = v_{\bf q}\frac{1-e^{-\left|{\bf q}\right|d}}{2},
    \,\,\,\,\,\,
    v_{\bf q}=\frac{2\pi e^2}{\epsilon\left|{\bf q}\right|}.
\end{equation}
Here, $d$ is the distance between the layers, and $\epsilon$ is the dielectric constant.
We also define
\[
\Upsilon^\pm_{\bf q} = U_{\bf q}\pm V_{\bf q},
\]
such that $\Upsilon^+_{\bf q}$ ($\Upsilon^-_{\bf q}$) corresponds to the intralayer (interlayer) interactions.

Projecting onto the active flat bands (or Landau levels) introduces additional form-factors to the density operators appearing in $H_C$,
\begin{equation}
    \Lambda_{\bf kk'} = \lambda_{\bf kk'}\tau^0+\varsigma_{\bf kk'}\tau^z.
\end{equation}
Here, $\varsigma_{\bf kk'}$ accounts for the possible difference in orbital content of the active bands in both layers.
For example, one layer may occupy a half-filled $N=0$ Landau level, while the other occupies $N=1$.

The band-projected Hamiltonian we consider, which includes interlayer hopping, is
\begin{align}
    H_{\rm sys}	&=\frac{1}{2A}\sum_{{\bf qkk'}}U_{{\bf q}}\psi_{{\bf k'-q}}^{\dagger}\left(\lambda_{{\bf k',k'-q}}+\varsigma_{{\bf k',k'-q}}\tau^{z}\right)\psi_{{\bf k'}}\psi_{{\bf k+q}}^{\dagger}\left(\lambda_{{\bf k,k+q}}+\varsigma_{{\bf k,k+q}}\tau^{z}\right)\psi_{{\bf k}}\nonumber\\
	&+\frac{1}{2A}\sum_{{\bf qkk'}}V_{{\bf q}}\psi_{{\bf k'-q}}^{\dagger}\left(\lambda_{{\bf k',k'-q}}\tau^{z}+\varsigma_{{\bf k',k'-q}}\right)\psi_{{\bf k'}}\psi_{{\bf k+q}}^{\dagger}\left(\lambda_{{\bf k,k+q}}\tau^{z}+\varsigma_{{\bf k,k+q}}\right)\psi_{{\bf k}}\nonumber\\
    &-J\sum_{\bf k}\psi^\dagger_{\bf k}\tau^x\psi_{\bf k},
\end{align}
where $\psi_{\bf k}$ is the electronic spinor projected onto the active bands, and $J$ is the amplitude of interlayer hopping.

\subsection{Hartree-Fock ground state}
We evaluate the Hartree-Fock energy, simplifying by taking $\lambda_{{\bf k,k}}=1$, $\varsigma_{{\bf k,k}}=0$, $\frac{1}{A}\sum_{{\bf k}}{\rm Tr}\left\{ P_{{\bf k}}\right\} =\frac{1}{A}\sum_{{\bf k}}\frac{1}{2}{\rm Tr}\left\{ \mathbb{1}_{\tau}\right\} =\frac{1}{A_{{\rm uc}}}$, where $A_{\rm uc}$ is the area of a unit-cell, and $P_{{\bf k}\alpha\beta}\equiv\frac{1}{2}\left(\delta_{\alpha\beta}+{\cal O}_{{\bf k}\alpha\beta}\right)$,
\begin{align}
    \frac{\left\langle H_{{C}}\right\rangle }{A}	&=\left(\frac{1}{A_{{\rm uc}}}\right)^{2}\left[\frac{U_{{\bf 0}}}{2}+\frac{V_{{\bf 0}}}{2}\left(\frac{1}{N}\sum_{{\bf k}}\frac{1}{2}{\rm Tr}\left\{ \tau^{z}{\cal O}_{{\bf k}}\right\} \right)^{2}\right]\nonumber\\
	&+\frac{1}{2A^{2}}\sum_{{\bf kk'}}U_{{\bf k-k'}}{\rm Tr}\left\{ \left(\lambda_{{\bf k,k'}}+\varsigma_{{\bf k,k'}}\tau^{z}\right)P_{{\bf k}}\left(\lambda_{{\bf k',k}}+\varsigma_{{\bf k',k}}\tau^{z}\right)\bar{P}_{{\bf k'}}\right\} \nonumber\\
	&+\frac{1}{2A^{2}}\sum_{{\bf kk'}}V_{{\bf k-k'}}{\rm Tr}\left\{ \left(\lambda_{{\bf k,k'}}\tau^{z}+\varsigma_{{\bf k,k'}}\right)P_{{\bf k}}\left(\lambda_{{\bf k',k}}\tau^{z}+\varsigma_{{\bf k',k}}\right)\bar{P}_{{\bf k'}}\right\}.
\end{align} 
Using the momentum independence of $P_{{\bf k}}$, such that $P\bar{P}=0$,
\begin{align}
    \frac{\left\langle H_{{C}}\right\rangle }{A}	&=\left(\frac{1}{A_{{\rm uc}}}\right)^{2}\left[\frac{U_{{\bf 0}}}{2}+\frac{V_{{\bf 0}}}{2}\left(\frac{1}{N}\sum_{{\bf k}}\frac{1}{2}{\rm Tr}\left\{ \tau^{z}{\cal O}_{{\bf k}}\right\} \right)^{2}\right]\nonumber\\
	&+\frac{1}{2A^{2}}\sum_{{\bf kk'}}\left(U_{{\bf k-k'}}\varsigma_{{\bf k,k'}}\varsigma_{{\bf k',k}}+V_{{\bf k-k'}}\lambda_{{\bf k,k'}}\lambda_{{\bf k',k}}\right){\rm Tr}\left\{ \tau^{z}P_{{\bf k}}\tau^{z}\bar{P}_{{\bf k'}}\right\}. 
\end{align}
We now use the ansatz ${\cal O}=X\tau^{x}+Y\tau^{y}+Z\tau^{z}$, with the constraint $X^{2}+Y^{2}+Z^{2}=1$,
\begin{align}
    \frac{\left\langle H_{C}\right\rangle }{A}	A_{{\rm uc}}=\frac{U_{{\bf 0}}+V_{{\bf 0}}}{2A_{{\rm uc}}}
	-\left(X^{2}+Y^{2}\right)\frac{1}{N^{2}}\sum_{{\bf kk'}}\frac{V_{{\bf 0}}-\left(U_{{\bf k-k'}}\varsigma_{{\bf k,k'}}\varsigma_{{\bf k',k}}+V_{{\bf k-k'}}\lambda_{{\bf k,k'}}\lambda_{{\bf k',k}}\right)}{2A_{{\rm uc}}}.
\end{align}
Incorporating the interlayer tunneling $J$ as well, we arrive at an estimate of the ground state energy,
\begin{align}
    E_{\rm HF}=\frac{\left\langle H_{\rm sys}\right\rangle }{A} A_{{\rm uc}}&
    =\frac{U_{{\bf 0}}+V_{{\bf 0}}}{2A_{{\rm uc}}}\nonumber\\
	&-\left(X^{2}+Y^{2}\right)E_Z -JX.
\end{align}
where $E_Z$ is the energy cost associated with layer polarization,
\begin{equation}
    E_Z= \frac{1}{N^{2}}\sum_{{\bf kk'}}\frac{V_{{\bf 0}}-\left(U_{{\bf k-k'}}\varsigma_{{\bf k,k'}}\varsigma_{{\bf k',k}}+V_{{\bf k-k'}}\lambda_{{\bf k,k'}}\lambda_{{\bf k',k}}\right)}{2A_{{\rm uc}}}.
\end{equation}
The system is expected to form interlayer coherence if $E_z>0$.
For concreteness, we henceforth consider the double-layer system to host the half-filled Landau levels of the same orbital nature on both layers.
This assumption translates to $\varsigma_{\bf k,k'}=0$, such that indeed one always finds $E_z\geq 0$ for the generic interactions we are interested in.

Notice that a finite $Z^2$ component is penalized by $E_{\rm z}$, but also $J/2$ (the factor of 2 comes from expanding around the HF ground state).
The $+\tau^x$ direction is further chosen by the tunneling $J$ term, as anticipated.
Henceforth, we concretely take
\begin{equation}
    {\cal O}=\tau^x,\label{eq:OPappendix}
\end{equation}
as the order parameter which characterizes the reference ground state $|\Psi_0\rangle$.

\subsection{Collective mode Hamiltonian (time-dependent Hartree-Fock)}
Here we briefly review the general method and results derived in Ref.~\cite{shavit2026parametricinstabilitiescorrelatedquantum}.
We parametrize small fluctuations about the HF ground state,
\begin{equation}
    |\Psi_\phi\rangle \equiv e^{-i{\hat F[\phi]}}|\Psi_0\rangle.
\end{equation}
Here, $\hat F$ generates the fluctuations (electron-hole excitations), 
\begin{equation}
    {\hat F}[\phi] = \sum_{\bf Q}\frac{1}{\sqrt{N}}\sum_{\bf p} \psi_{{\bf p+Q}\mu}^{\dagger}\phi_{{\bf Q}}^{\mu\nu}\left({\bf p}\right)\psi_{{\bf p}\nu}.\label{eq:Ffluctautiongenerator}
\end{equation}
We note that the parts of $\phi_{\bf Q}$ which commute with $\cal O$ do not create excitations above $|\Psi_0\rangle$, and result in $|\Psi_\phi\rangle$ having an identical density matrix.
Thus, $\left\{\phi_{\bf Q},{\cal O}\right\}=0$.
This suggests that we should decompose the fluctuation matrix in terms of the set $\left\{{{\cal M}^i}\right\}$, denoting the set of linearly independent matrices in the internal Hilbert space (in our case it would consist of the Pauli matrices $\tau^i$) which anti-commute with $\cal O$,
\begin{equation}
    \phi^{\mu\nu}_{{\bf Q}}\left({\bf p}\right)=\sum_{i}\left[{{\cal M}^{i}}\right]^{\mu\nu}\Phi_{{\bf Q}}^{i}\left({\bf p}\right).\label{eq:fluctuationgeneratordecomposed}
\end{equation}

To obtain the dynamics of small fluctuations, we derive the Lagrangian to quadratic order in $\Phi$,
\begin{equation}
    {\cal L=}{\cal B}-{\cal H},
\end{equation}
\begin{equation}
    {\cal B}= \langle\Psi_\phi| i\frac{d}{dt}|\Psi_\phi\rangle,
    \,\,\,\,\,
    {\cal H}= \langle\Psi_\phi| H_{\rm sys}|\Psi_\phi\rangle.
\end{equation}
As demonstrated in~\cite{shavit2026parametricinstabilitiescorrelatedquantum}, the kinetic Berry term may be written as 
\begin{equation}
    {\cal {B}}=\sum_{\bf Q}\frac{1}{2}\Phi_{{\bf Q}}^{\dagger}{\cal \tilde{B}}_{{\bf Q}}\frac{d}{dt}\Phi_{{\bf Q}},
    \,\,\,\,\,\,\,\,
    {\cal \tilde{B}}_{{\bf Q}}^{ij}\left({\bf p,p'}\right)={\rm Tr}\left\{ -\frac{i}{2}\left[{\cal M}^{i},{\cal M}^{j}\right]{\cal O}\right\} \delta_{{\bf pp'}}.
    \label{eq:Bmatrixvectorized}
\end{equation}
The expression above signals that $\cal O$ defines  pairs of conjugate canonical variables , embodied by the ${\cal M}^i$ matrices.

The second part of the action is obtained by expansion of the Hamiltonian term,
\begin{equation}
    {\cal H}\approx E_0-\frac{1}{2}\langle\Psi_0| \left[{\hat F},\left[{\hat F},H_{\rm sys}\right]\right]|\Psi_0\rangle,\label{eq:Hexpansion}
\end{equation}
which may once again be cast in the more compact form,
\begin{equation}
    {\cal {H}}=\sum_{\bf Q}\frac{1}{2}\Phi_{{\bf Q}}^{\dagger}{\cal \tilde{H}}_{{\bf Q}}\Phi_{{\bf Q}}.\label{eq:Hmatrixvectorized}
\end{equation}
The expression for ${\cal \tilde{H}}_{{\bf Q}}^{ij}\left({\bf p,p'}\right)$ will be derived below for our specific system of interest.

The equation of motion extracted from the effective Lagrangian is,
\begin{equation}
    i\frac{d}{dt}\Phi_{\bf Q}=i{\cal \tilde{B}}^{-1}_{{\bf Q}}{\cal \tilde{H}}_{{\bf Q}}\Phi_{\bf Q}
    \equiv
    {\cal D}_{{\bf Q}}\Phi_{\bf Q},\label{eq:EOM}
\end{equation}
where ${\cal D}_{{\bf Q}}$ is the dynamic matrix, diagonalized by a similarity transformation,
\begin{equation}
    T_{\bf Q}^{-1}{\cal D}_{\bf Q}T_{\bf Q}= \begin{pmatrix}{\cal E}_{{\bf Q}} & 0\\
0 & -{\cal E}_{{\bf Q}}
\end{pmatrix}.\label{eq:Ddiagonalization}
\end{equation}
${\cal E}_{{\bf Q}}$ is a diagonal matrix whose entries ${\cal E}_{n,{\bf Q}}$ are positive, and comprise the spectrum of collective excitations.
A related transformation involving the matrix $T_{\bf Q}$ encodes the Bogoliubov transformation necessary to diagonalize $\cal H$,
\begin{equation}
    T_{\bf Q}^{\dagger}{\cal \tilde{H}}_{{\bf Q}}T_{\bf Q}=
    \begin{pmatrix}{\cal E}_{{\bf Q}} & 0\\
0 & {\cal E}_{{\bf Q}}
\end{pmatrix}.\label{eq:diagonalizedH}
\end{equation}
Notice that the transformation matrix $T_{\bf Q}$ is not necessarily unitary.
We now write $\cal H$ in a more compelling form, 
\begin{equation}
    {\cal H}=\sum_{n,\bf Q}{\cal E}_{n,{\bf Q}}a_{n,{\bf Q}}^\dagger a_{n,{\bf Q}},
    \,\,\,\,\,\,\,
    a_{n,{\bf Q}}=\left[T^{-1}_{\bf Q}\Phi_{\bf Q}\right]_n.\label{eq:Hdiagonalstatic}
\end{equation}
Formally, one promotes the $a_{n,{\bf Q}}$ c-numbers to quantum 
bosonic annihilation operators, obtaining the quantum Hamiltonian projected to the low-lying subspace in the vicinity of $|\Psi_0\rangle$.

\subsubsection{Quantum Hall double layer}
Given our obtained Hartree-Fock order parameter Eq.~\eqref{eq:OPappendix}, the relevant fluctuation matrices are 
${\cal M}=\tau^y,\tau^z$.
The kinetic Berry part,
\begin{equation}
    {\cal B}=\sum_{{\bf Q}}\frac{1}{N}\sum_{{\bf pp'}}\left[\Phi_{{\bf Q}}\left({\bf p'}\right)\right]^{*}\begin{pmatrix}0 & 1\\
-1 & 0
\end{pmatrix} \delta_{{\bf pp'}}\frac{d}{dt}\Phi_{{\bf Q}}\left({\bf p}\right).
\end{equation}
As anticipated, fluctuations encoded by small $\tau^y$ and $\tau^z$ rotations are canonically conjugate.

Straightforward calculations produce the following expressions for the interacting part of the Hamiltonian, which we separate to terms proportional to $U_{\bf q}$ or $V_{\bf q}$,
\begin{equation}
    \frac{1}{2}\left\langle \left[\hat{F},\left[\hat{F},H_{C}^{\left(U\right)}\right]\right]\right\rangle 	=\sum_{{\bf Q}}\frac{A_{\rm uc}}{A^2}\sum_{ij{\bf kk'}}\left[\Phi_{{\bf Q}}^{j}\left({\bf k'}\right)\right]^{*}\left[U_{{\bf k-k'}}\lambda_{{\bf {\bf k'k}}}\lambda_{{\bf k+Q},{\bf k'+Q}}-\delta_{{\bf kk'}}\sum_{{\bf p}}U_{{\bf k-p}}\lambda_{{\bf {\bf pk}}}\lambda_{{\bf kp}}\right]\delta^{ij}\Phi_{{\bf Q}}^{i}\left({\bf k}\right),
\end{equation}
\begin{align}
    \frac{1}{2}\left\langle \left[\hat{F},\left[\hat{F},H_{C}^{\left(V\right)}\right]\right]\right\rangle 	&=\sum_{{\bf Q}}\frac{A_{\rm uc}}{A^2}\sum_{{\bf kk'}}\left[\Phi_{{\bf Q}}^{j}\left({\bf k'}\right)\right]^{*}\left[\delta_{{\bf kk'}}\sum_{{\bf p}}V_{{\bf k-p}}\lambda_{{\bf {\bf pk}}}\lambda_{{\bf kp}}-V_{{\bf k-k'}}\lambda_{{\bf k'k}}\lambda_{{\bf k+Q},{\bf k'+Q}}\right]\delta^{ij}\Phi_{{\bf Q}}^{i}\left({\bf k}\right)
	\nonumber\\
    &+2\sum_{{\bf Q}}\frac{A_{\rm uc}}{A^2}\sum_{{\bf kk'}}\left[\Phi_{{\bf Q}}^{j}\left({\bf k'}\right)\right]^{*}\left[V_{{\bf k-k'}}\lambda_{{\bf k'k}}\lambda_{{\bf k+Q},{\bf k'+Q}}-V_{{\bf Q}}\lambda_{{\bf k'},{\bf k'+Q}}\lambda_{{\bf k+Q},{\bf k}}\right]\delta^{iy}\Phi_{{\bf Q}}^{i}\left({\bf k}\right).
\end{align}
Notice that the last term appears only for ${\cal M}=\tau^y$.
This matrix generates layer polarization, so we may interpret the ${\bf Q=0}$ part of this term as coinciding with $E_{\rm z}$.
The term proportional to the interlayer tunneling is
\begin{equation}
    \frac{1}{2}\left\langle \left[\hat{F},\left[\hat{F},H_{J}\right]\right]\right\rangle 	=-2J\sum_{{\bf Q}}\frac{1}{N}\sum_{ij{\bf pp'}}\left[\Phi_{{\bf Q}}^{j}\left({\bf p'}\right)\right]^{*}\delta_{{\bf pp'}}\delta^{ij}\Phi_{{\bf Q}}^{i}\left({\bf p}\right).
\end{equation}
We collect various terms as
\begin{equation}
    {\cal H}={\cal H}_{0}+{\cal H}_{{\rm Z}}+{\cal H}_{J},
\end{equation}
where
\begin{equation}
    {\cal H}_{{\rm 0}}	=2\sum_{{\bf Q}}\frac{A_{\rm uc}}{A^2}\sum_{ij{\bf kk'}}\left[\Phi_{{\bf Q}}^{j}\left({\bf k'}\right)\right]^{*}\left[\delta_{{\bf kk'}}\sum_{{\bf p}}\Upsilon^{-}_{{\bf k-p}}\lambda_{{\bf {\bf pk}}}\lambda_{{\bf kp}}-\Upsilon^{-}_{{\bf k-k'}}\lambda_{{\bf {\bf k'k}}}\lambda_{{\bf k+Q},{\bf k'+Q}}\right]\delta^{ij}\Phi_{{\bf Q}}^{i}\left({\bf k}\right),
\end{equation}
\begin{equation}
    {\cal H}_{{\rm Z}}=2\sum_{{\bf Q}}\frac{A_{\rm uc}}{A^2}\sum_{{\bf kk'}}\left[\Phi_{{\bf Q}}^{j}\left({\bf k'}\right)\right]^{*}\left[V_{{\bf Q}}\lambda_{{\bf k'},{\bf k'+Q}}\lambda_{{\bf k+Q},{\bf k}}-V_{{\bf k-k'}}\lambda_{{\bf k'k}}\lambda_{{\bf k+Q},{\bf k'+Q}}\right]\delta^{iy}\Phi_{{\bf Q}}^{i}\left({\bf k}\right),
\end{equation}
\begin{equation}
    {\cal H}_{J}=2J\sum_{{\bf Q}}\frac{1}{N}\sum_{ij{\bf pp'}}\left[\Phi_{{\bf Q}}^{j}\left({\bf p'}\right)\right]^{*}\delta_{{\bf pp'}}\delta^{ij}\Phi_{{\bf Q}}^{i}\left({\bf p}\right).
\end{equation}

\subsubsection{Single-mode approximation}
We are interested in the long wavelength and low-energy behavior of these excitations.
We thus use the following approximate substitution,
\[\Phi_{{\bf Q}}^{i}\left({\bf k}\right)\to{\cal F}_{{\bf Q}}^{i}\lambda_{{\bf k,k+Q}},
\,\,\,\,\,\,\,\,
\left[\Phi_{{\bf Q}}^{j}\left({\bf k'}\right)\right]^{*}\to{\cal F}_{{\bf -Q}}^{j}\lambda_{{\bf k'+Q,k'}}.\]
Plugging these in to the expressions above,
\begin{equation}
    {\cal B}=4\cdot\frac{1}{4}\sum_{{\bf Q}}{\cal F}_{{\bf -Q}}^{j}\begin{pmatrix}0 & 1\\
-1 & 0
\end{pmatrix}\frac{d}{dt}{\cal F}_{{\bf Q}}^{i}\left[\frac{1}{N}\sum_{{\bf k}}\lambda_{{\bf k+Q,k}}\lambda_{{\bf k,k+Q}}\right],\label{eq:Bsmaapp}
\end{equation}
\begin{equation}
    {\cal H}_{{\rm 0}}	=4\sum_{{\bf Q},i}{\cal F}_{{\bf -Q}}^{i}{\cal F}_{{\bf Q}}^{i}\frac{A_{\rm uc}}{A^{2}}\sum_{{\bf kk'}}\frac{\Upsilon^{-}_{{\bf k-k'}}}{2}\lambda_{{\bf k,k+Q}}\left[\lambda_{{\bf k+Q,k}}\lambda_{{\bf kk'}}-\lambda_{{\bf k+Q},{\bf k'+Q}}\lambda_{{\bf k'+Q,k'}}\right]\lambda_{{\bf {\bf k'k}}},
\end{equation}
\begin{align}
    {\cal H}_{{\rm Z}}	&=4\sum_{{\bf Q}}{\cal F}_{{\bf -Q}}^{y}{\cal F}_{{\bf Q}}^{y}\frac{A_{\rm uc}}{A^{2}}\sum_{{\bf kk'}}\lambda_{{\bf k,k+Q}}\lambda_{{\bf k'+Q,k'}}\left[\frac{V_{{\bf Q}}\lambda_{{\bf k'},{\bf k'+Q}}\lambda_{{\bf k+Q},{\bf k}}-V_{{\bf k-k'}}\lambda_{{\bf k'k}}\lambda_{{\bf k}{\bf k'}}}{2}\right]
	\nonumber\\&+4\sum_{{\bf Q}}{\cal F}_{{\bf -Q}}^{y}{\cal F}_{{\bf Q}}^{y}\frac{A_{\rm uc}}{A^{2}}\sum_{{\bf kk'}}\frac{V_{{\bf k-k'}}}{2}\lambda_{{\bf k,k+Q}}\lambda_{{\bf k'+Q,k'}}\left[\lambda_{{\bf k}{\bf k'}}-\lambda_{{\bf k+Q},{\bf k'+Q}}\right]\lambda_{{\bf k'k}}
\end{align}
\begin{equation}
    {\cal H}_{J}=4\frac{J}{2}\sum_{{\bf Q}}\sum_{i}{\cal F}_{{\bf -Q}}^{i}{\cal F}_{{\bf Q}}^{i}\left[\frac{1}{N}\sum_{{\bf k}}\lambda_{{\bf k+Q,k}}\lambda_{{\bf k,k+Q}}\right]
\end{equation}

Let us examine the ${\cal H}_0$ term first.
Since we are interested in the lowest order (quadratic) $\bf Q$ terms, we can simplify the following sum,
\begin{align}
    I_{{\bf Q}}	&=\sum_{{\bf kk'}}\Upsilon_{{\bf k-k'}}^{-}\lambda_{{\bf k,k+Q}}\left[\lambda_{{\bf k+Q,k}}\lambda_{{\bf kk'}}-\lambda_{{\bf k+Q},{\bf k'+Q}}\lambda_{{\bf k'+Q,k'}}\right]\lambda_{{\bf {\bf k'k}}}\nonumber\\
	&\approx\sum_{{\bf kk'}}\Upsilon_{{\bf k-k'}}^{-}\lambda_{{\bf k,k+Q}}\lambda_{{\bf kk'}}\lambda_{{\bf {\bf k'k}}}-\sum_{{\bf kk'}}\Upsilon_{{\bf k-k'}}^{-}\lambda_{{\bf k,k+Q}}\lambda_{{\bf k+Q},{\bf k'+Q}}\lambda_{{\bf {\bf k'k}}}\nonumber\\
	&\approx\sum_{{\bf kk'}}\Upsilon_{{\bf k-k'}}^{-}\left[\lambda_{{\bf kk'}}-\lambda_{{\bf k+Q},{\bf k'+Q}}\right]\lambda_{{\bf {\bf k'k}}}.
\end{align}
By performing a similar manipulation on the term which appears in ${\cal H}_Z$, we can collect terms and write
\begin{align}
{\cal H}_{{\rm 0}}+{\cal H}_{{\rm z}} & \approx 4\sum_{{\bf Q}}{\cal F}_{{\bf -Q}}^{z}{\cal F}_{{\bf Q}}^{z}\frac{A_{\rm uc}}{A^{2}}\sum_{{\bf kk'}}\frac{\Upsilon_{{\bf k-k'}}^{-}}{2}\left[\lambda_{{\bf {\bf k'k}}}-\lambda_{{\bf k'+Q},{\bf k+Q}}\right]\lambda_{{\bf kk'}}\nonumber\\
 & +4\sum_{{\bf Q},i}{\cal F}_{{\bf -Q}}^{y}{\cal F}_{{\bf Q}}^{y}\frac{A_{\rm uc}}{A^{2}}\sum_{{\bf kk'}}\frac{\Upsilon_{{\bf k-k'}}^{+}}{2}\left[\lambda_{{\bf {\bf k'k}}}-\lambda_{{\bf k'+Q},{\bf k+Q}}\right]\lambda_{{\bf kk'}}\nonumber\\
 & +4\sum_{{\bf Q}}{\cal F}_{{\bf -Q}}^{y}{\cal F}_{{\bf Q}}^{y}E_{{\rm Z}}.\label{eq:h0hzapp}
\end{align}
We note the anticipated appearance of $E_Z$, which is the energy associated with the global (${\bf Q}=0$) $\tau^y$ rotation. 
That rotation generates a layer-polarized ($\sim\tau^z$) component in the order parameter.
The first two lines, as we show below, will correspond to ``stiffness'' terms.

We calculate some useful expressions.
Specializing to the quantum Hall double layer case, let us express
\begin{equation}
    \lambda_{{\bf kk'}}=e^{i\frac{\ell_{B}^{2}}{2}\left({\bf k\times k'}\right)}f\left(\left|{\bf k-k'}\right|\right),\label{eq:applamda_f_definition}
\end{equation}
where the function $f$ will be specified later.
Let us expand,
\begin{align}
    \frac{1}{A^{2}}\sum_{{\bf kk'}}\frac{\Upsilon_{{\bf k-k'}}^{\pm}}{2}\left[\lambda_{{\bf {\bf k'k}}}-\lambda_{{\bf k'+Q},{\bf k+Q}}\right]\lambda_{{\bf kk'}}&=\frac{1}{A_{{\rm uc}}^{2}}\frac{1}{N^{2}}\sum_{{\bf kk'}}\frac{\Upsilon_{{\bf k-k'}}^{\pm}}{2}f^{2}\left(\left|{\bf k-k'}\right|\right)\left[1-e^{i\frac{\ell_{B}^{2}}{2}{\bf Q\times\left(k-k'\right)}}\right]\nonumber\\
    &\approx\frac{1}{A_{{\rm uc}}}\frac{1}{A}\sum_{{\bf q}}\frac{\Upsilon_{{\bf q}}^{\pm}}{2}f^{2}\left(\left|{\bf q}\right|\right)\left[\frac{1}{8}\left(\ell_{B}{\bf Q\times q}\ell_{B}\right)^{2}\right]\nonumber\\
    &\approx\frac{1}{A_{{\rm uc}}}\left|{\bf Q}\ell_{B}\right|^{2}\int dq\frac{\Upsilon_{q}^{\pm}}{4\pi}qf^{2}\left(q\right)\int\frac{d\theta}{2\pi}\left[\frac{\left(q\ell_{B}\right)^{2}}{8}\sin^{2}\theta\right]\nonumber\\
    &=\frac{1}{A_{{\rm uc}}}\left|{\bf Q}\ell_{B}\right|^{2}\int dq\frac{\Upsilon_{q}^{\pm}}{4\pi}qf^{2}\left(q\right)\frac{\left(q\ell_{B}\right)^{2}}{16}\nonumber\\
    &\equiv\frac{1}{2}\rho^{\pm}\left|{\bf Q}\right|^{2},
\end{align}
with the definition
\begin{equation}
    \rho^{\pm}=\frac{e^{2}}{16\epsilon\ell_{B}}\int dx\left[\frac{\Upsilon^{\pm}}{v}\right]_{q\to x/\ell_{B}}f^{2}\left(x/\ell_{B}\right)x^{2}.
\end{equation}
The final term in Eq.~\eqref{eq:h0hzapp} requires the following calculation,
\begin{align}
    E_{Z}	&=\frac{1}{N}\frac{1}{A}\sum_{{\bf kk'}}\frac{V_{{\bf 0}}}{2}-\frac{1}{N}\frac{1}{A}\sum_{{\bf kk'}}\frac{V_{{\bf k-k'}}f^{2}\left(\left|{\bf k-k'}\right|\right)}{2}\nonumber\\
	&=\frac{1}{A}\sum_{{\bf q}}\frac{V_{{\bf 0}}}{2}-\frac{1}{A}\sum_{{\bf {\bf q}}}\frac{V_{{\bf q}}f^{2}\left(\left|{\bf q}\right|\right)}{2}\nonumber\\
	&=\frac{\pi e^{2}}{\epsilon}\int d^{2}{\bf q}\left[d-\frac{1-e^{-\left|{\bf q}\right|d}}{\left|{\bf q}\right|}f^{2}\left(\left|{\bf q}\right|\right)\right]\nonumber\\
	&=\frac{e^{2}}{2\epsilon\ell_{B}}\left[\frac{d}{\ell_{B}}-\int dx\left(1-e^{-\frac{d}{\ell_{B}}x}\right)f^{2}\left(x/\ell_{B}\right)\right].
\end{align}

In the case of the lowest Landau level,
$\lambda_{{\bf kk'}}=e^{i\frac{\ell_{B}^{2}}{2}\left({\bf k\times k'}\right)} e^{-\frac{1}{4}\left(\left|{\bf k-k'}\right|\ell_{B}\right)^{2}}$, such that
\begin{equation}
    E_{Z}=\frac{e^{2}}{2\epsilon\ell_{B}}\left[\hat{d}-\int dx\left(1-e^{-\hat{d}x}\right)e^{-\frac{1}{2}x^{2}}\right],\label{eq:EZapp}
\end{equation}
and we defined the dimensionless distance $\hat{d}\equiv d/\ell_B$.
It is interesting to examine the sensitivity of $E_Z$ to this dimensionless parameter,
\begin{align}
    \partial_{\hat{d}}E_{Z}	&=\frac{e^{2}}{2\epsilon\ell_{B}}\left[1-\int dxe^{-\hat{d}x}e^{-\frac{1}{2}x^{2}}x\right]\nonumber\\
	&=\frac{e^{2}}{2\epsilon\ell_{B}}\sqrt{\frac{\pi}{2}}\hat{d}e^{\frac{1}{2}\hat{d}^{2}}{\rm erfc}\left(\frac{\hat{d}}{\sqrt{2}}\right).\label{eq:dezapp}
\end{align}
For the sake of completeness, the corresponding expressions for the stiffness are,
\begin{equation}
    \rho^{+}=\sqrt{\frac{\pi}{32}}\frac{e^{2}}{\epsilon\ell_{B}},
\end{equation}
\begin{equation}
    \rho^{-}/\rho^{+}=\left(1+\hat{d}^{2}\right)e^{\frac{1}{2}\hat{d}^{2}}{\rm erfc}\left(\frac{\hat{d}}{\sqrt{2}}\right)-\sqrt{\frac{2}{\pi}}\hat{d}.
\end{equation}

It will be worthwhile examining the quantity
$\frac{\partial_{\hat{d}}E_Z}{E_Z}$, which will play a role in the system's susceptibility to external driving.
Examining Eqs.~\eqref{eq:EZapp},~\eqref{eq:dezapp}, the small $\hat{d}$ behavior of this quantity is
\[\frac{\partial_{\hat{d}}E_Z}{E_Z}\approx2\frac{\ell_B}{d}.\]
As is apparent from Fig.~\ref{fig:dez}, the above is a fairly accurate approximation.
\begin{figure}
    \centering
    \includegraphics[width=0.5\linewidth]{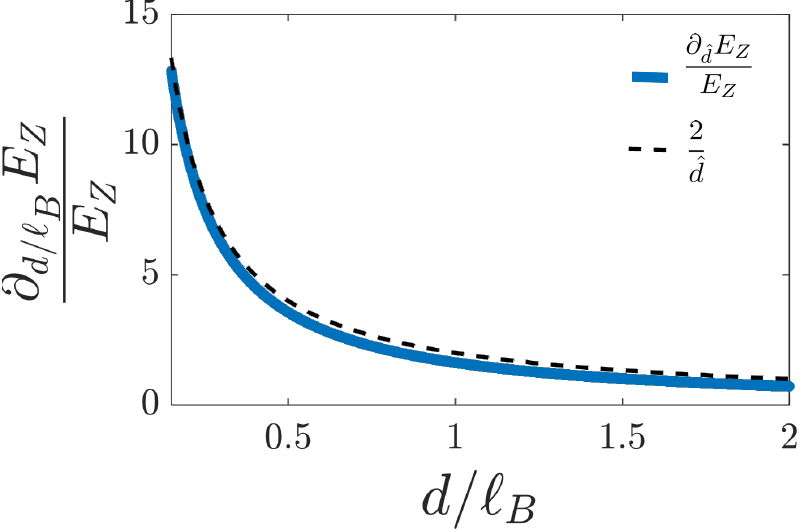}
    \caption{The sensitivity of the capacitive energy scale $E_Z$ to a change of the interlayer distance (blue), see Eqs.~\eqref{eq:EZapp},~\eqref{eq:dezapp}.
    The black dashed line is the approximate behavior $\sim\frac{2}{\hat{d}}$.}
    \label{fig:dez}
\end{figure}

A similar quantity will be needed for the behavior of the interlayer hybridization $J$, whose behavior is approximated by a simple exponential,
\begin{equation}
    J=J_0e^{-d/\xi},
\end{equation}
where $\xi$ is some characteristic tunneling decay length scale.
For two graphene monolayers, we estimate $J_0\approx100\,{\rm meV}$.
In the experiment reported in Ref.~~\cite{tutuc_double_monolayer_graphene_PhysRevLett.129.187701}, the hybridization scale between two graphene sheets separated by a 2 nm hBN spacer was estimated to be $\sim 1\,\mu{\rm eV}$.
Consequently, we may roughly estimate $\xi\approx0.17\,{\rm nm}$.
Finally,
\[
\frac{\partial_d J}{J}=-\frac{1}{\xi}.
\]

\subsubsection{Continuum low-energy model}
We now turn to a continuum description of the long-wavelength collective fluctuations.
Eq.~\eqref{eq:Bsmaapp} implies that we should define the fields
\begin{equation}
    {\cal F}_{{\bf Q}}^{y}=\frac{1}{\sqrt{A}}\int d^{2}{\bf x}\boldsymbol{\varphi}\left({\bf x}\right)e^{-i{\bf Q}\cdot{\bf x}},
    \,\,\,\,\,\,\,
    {\cal F}_{{\bf Q}}^{z}=\frac{1}{\sqrt{A}}\int d^{2}{\bf x}\boldsymbol{\pi}\left({\bf x}\right)e^{-i{\bf Q}\cdot{\bf x}},
\end{equation}
or conversely
\begin{equation}
    \boldsymbol{\varphi}\left({\bf x}\right)=\frac{1}{\sqrt{A}}\sum_{{\bf Q}}{\cal F}_{{\bf Q}}^{y}e^{i{\bf Q}\cdot{\bf x}},
    \,\,\,\,\,\,\,
    \boldsymbol{\pi}\left({\bf x}\right)=\frac{1}{\sqrt{A}}\sum_{{\bf Q}}{\cal F}_{{\bf Q}}^{z}e^{i{\bf Q}\cdot{\bf x}}.
\end{equation}
These definitions ensure canonical commutation relations once we promote to quantum operators,
\begin{equation}
    \left[\boldsymbol{\varphi}\left({\bf x}\right),\boldsymbol{\pi}\left({\bf x'}\right)\right]=i\delta\left({\bf x-x'}\right).
\end{equation}
Finally, we obtain the following Hamiltonian,
\begin{equation}
    {\cal H}=\int d^{2}{\bf x}\left[\frac{\rho_{+}}{2}\left|\ell_{B}\nabla\boldsymbol{\varphi}\right|^{2}+\frac{\rho_{-}}{2}\left|\ell_{B}\nabla\boldsymbol{\pi}\right|^{2}+E_{Z}\boldsymbol{\varphi}^{2}+\frac{J}{2}\left(\boldsymbol{\varphi}^{2}+\boldsymbol{\pi}^{2}\right)\right].
\end{equation}
(We have replaced $A_{\rm uc}\to\ell_B^2$.)

\subsubsection{Diagonalization of the collective modes}
Let us consider the eigenmodes of the above Hamiltonian in a finite-size system.
Without loss of generality, consider a rectangular geometry with dimensions $A=L_x\times L_y$.
The appropriate boundary conditions for the fields $\boldsymbol{\varphi}$ and $\boldsymbol{\pi}$ are Neumann boundary conditions, i.e., the normal derivative vanishes at the boundary.
The reason is that $\boldsymbol{\pi}$ corresponds to a rotation of the order parameter in the $\tau^x-\tau^y$ plane.
Consequently, and in analogy with superfluidity, $\nabla\boldsymbol{\pi}$ corresponds to currents flowing in opposite directions in the two layers.
We thus decompose (using the shorthand $\boldsymbol{\kappa}=nm$),
\begin{equation}
    \boldsymbol{\varphi}\left({\bf x}\right)=\sum_{\boldsymbol{\kappa}}\boldsymbol{\varphi}_{\boldsymbol{\kappa}}\phi_{\boldsymbol{\kappa}}\left({\bf x}\right),\,\,\,\,\,\,\,\,\,\boldsymbol{\pi}\left({\bf x}\right)=\sum_{\boldsymbol{\kappa}}\boldsymbol{\pi}_{{\bf k}}\phi_{\boldsymbol{\kappa}}\left({\bf x}\right),
\end{equation}
\begin{equation}
    \boldsymbol{\varphi}_{\boldsymbol{\kappa}}=\int d^{2}{\bf x}\boldsymbol{\varphi}\left({\bf x}\right)\phi_{\boldsymbol{\kappa}}\left({\bf x}\right),\,\,\,\,\,\,\,\,\,\boldsymbol{\pi}_{\boldsymbol{\kappa}}=\int d^{2}{\bf x}\boldsymbol{\pi}\left({\bf x}\right)\phi_{\boldsymbol{\kappa}}\left({\bf x}\right),
\end{equation}
\begin{equation}
    \phi_{nm}\left({\bf x}\right)=\frac{\sqrt{\left(2-\delta_{n,0}\right)\left(2-\delta_{m,0}\right)}}{\sqrt{A}}\cos\left(\frac{n\pi}{L_x}x\right)\cos\left(\frac{m\pi}{L_y}y\right),\,\,\,\,\,\,\,\,\,n,m\geq0.
\end{equation}
The envelope functions are orthonormal such that
$\int d{\bf x}\phi_{\boldsymbol{\kappa}}\left({\bf x}\right)\phi_{\boldsymbol{\kappa'}}\left({\bf x}\right)=\delta_{{\bf kk'}}.$
This ensures the canonical commutation relations,
\begin{equation}
\left[\boldsymbol{\varphi}_{\boldsymbol{\kappa}},\boldsymbol{\pi}_{\boldsymbol{\kappa}}\right]=i\delta_{\boldsymbol{\kappa\kappa'}}.
\end{equation}
The resulting standing-wave Hamiltonian is ($\left|\boldsymbol{\kappa}\right|^2=\left(\frac{n\pi}{L_x}\right)^2+\left(\frac{m\pi}{L_y}\right)^2$),
\begin{equation}
    {\cal H}=\sum_{\boldsymbol{\kappa}}\left[\left(\frac{\rho_{+}}{2}\left|\ell_{B}\boldsymbol{\kappa}\right|^{2}+E_{Z}+\frac{J}{2}\right)\boldsymbol{\varphi}_{\boldsymbol{\kappa}}^{2}+\left(\frac{\rho_{-}}{2}\left|\ell_{B}\boldsymbol{\kappa}\right|^{2}+\frac{J}{2}\right)\boldsymbol{\pi}_{\boldsymbol{\kappa}}^{2}\right].
\end{equation}

Employ a Bogoliubov transformation to diagonalize the Hamiltonian,
\begin{equation}
    \begin{pmatrix}\boldsymbol{\varphi}_{\boldsymbol{\kappa}}\\
\boldsymbol{\pi}_{\boldsymbol{\kappa}}
\end{pmatrix}=T_{\boldsymbol{\kappa}}\begin{pmatrix}a_{\boldsymbol{\kappa}}\\
a_{\boldsymbol{\kappa}}^{\dagger}
\end{pmatrix},
\end{equation}
\begin{equation}
    T_{\boldsymbol{\kappa}}=\frac{1}{\sqrt{2}}\begin{pmatrix}\alpha_{\boldsymbol{\kappa}} & \alpha_{\boldsymbol{\kappa}}\\
-i\alpha_{\boldsymbol{\kappa}}^{-1} & i\alpha_{\boldsymbol{\kappa}}^{-1}
\end{pmatrix},\,\,\,\,\,\,\,T_{\boldsymbol{\kappa}}^{-1}=\frac{1}{\sqrt{2}}\begin{pmatrix}\alpha_{\boldsymbol{\kappa}}^{-1} & i\alpha_{\boldsymbol{\kappa}}\\
\alpha_{\boldsymbol{\kappa}}^{-1} & -i\alpha_{\boldsymbol{\kappa}}
\end{pmatrix}.
\end{equation}
This results in the bosonic commutation relations
$\left[a_{\boldsymbol{\kappa}},a_{\boldsymbol{\kappa'}}^{\dagger}\right]	=\delta_{{\bf \boldsymbol{\kappa\kappa'}}}$, as expected.
The appropriate choice of $\alpha_{\boldsymbol{\kappa}}$ is
\begin{equation}
    \alpha_{\boldsymbol{\kappa}}=\left(\frac{\frac{\rho_{-}}{2}\left|\ell_{B}\boldsymbol{\kappa}\right|^{2}+\frac{J}{2}}{\frac{\rho_{+}}{2}\left|\ell_{B}\boldsymbol{\kappa}\right|^{2}+E_{Z}+\frac{J}{2}}\right)^{1/4},
\end{equation}
leading to the normal form
\begin{equation}
    {\cal H}=\sum_{\boldsymbol{\kappa}}{\cal E}_{\boldsymbol{\kappa}}\left(a_{\boldsymbol{\kappa}}^{\dagger}a_{\boldsymbol{\kappa}}+\frac{1}{2}\right),
\end{equation}
\begin{equation}
    {\cal E}_{\boldsymbol{\kappa}}=2\sqrt{\left(\frac{\rho_{-}}{2}\left|\ell_{B}\boldsymbol{\kappa}\right|^{2}+\frac{J}{2}\right)\left(\frac{\rho_{+}}{2}\left|\ell_{B}\boldsymbol{\kappa}\right|^{2}+E_{Z}+\frac{J}{2}\right)}.
\end{equation}
In the long wavelength limit, and assuming (reasonably) $E_Z\gg J$, we may recast this as
\begin{equation}
     {\cal E}_{\boldsymbol{\kappa}}\approx
     \sqrt{\left|v\boldsymbol{\kappa}\right|^{2}+{\cal E}_{\boldsymbol{0}}^{2}},
\end{equation}
with the velocity of the (gapped) Goldstone mode, $v\approx\ell_{B}\sqrt{2\rho_{-}E_{Z}}$.

\subsubsection{Fidelity susceptibility}
We denote the ground state n the presence of quantum fluctuations as the vacuum of al $a_{\boldsymbol{\kappa}}$ bosons,
\begin{equation}
    |{\rm GS}\rangle=\prod_{\boldsymbol{\kappa}}|0\rangle_{\boldsymbol{\kappa}},
    \,\,\,\,\,\,\,\,
    a_{\boldsymbol{\kappa}}|0\rangle_{\boldsymbol{\kappa}}=0.
\end{equation}
considering a different instantiation of the system, which is diagonalized by $d_{\boldsymbol{\kappa}}$ bosons,
\begin{equation}
    \begin{pmatrix}d_{\boldsymbol{\kappa}}\\
d_{\boldsymbol{\kappa}}^{\dagger}
\end{pmatrix}=\frac{1}{\sqrt{2}}\begin{pmatrix}\beta_{\boldsymbol{\kappa}}^{-1} & i\beta_{\boldsymbol{\kappa}}\\
\beta_{\boldsymbol{\kappa}}^{-1} & -i\beta_{\boldsymbol{\kappa}}
\end{pmatrix}\begin{pmatrix}\boldsymbol{\varphi}_{\boldsymbol{\kappa}}\\
\boldsymbol{\pi}_{\boldsymbol{\kappa}}
\end{pmatrix},
\end{equation}
we may investigate how the vacuum state changes.
Manipulating the above relation, we may write it as
\begin{equation}
\begin{pmatrix}d_{\boldsymbol{\kappa}}\\
d_{\boldsymbol{\kappa}}^{\dagger}
\end{pmatrix}=F_{\boldsymbol{\kappa}}^{-1}\begin{pmatrix}1 & s_{\boldsymbol{\kappa}}\\
s_{\boldsymbol{\kappa}} & 1
\end{pmatrix}\begin{pmatrix}a_{\boldsymbol{\kappa}}\\
a_{\boldsymbol{\kappa}}^{\dagger}
\end{pmatrix},\,\,\,\,\,\,s_{\boldsymbol{\kappa}}=\frac{\alpha_{\boldsymbol{\kappa}}^{2}-\beta_{\boldsymbol{\kappa}}^{2}}{\alpha_{\boldsymbol{\kappa}}^{2}+\beta_{\boldsymbol{\kappa}}^{2}},\,\,\,\,\,\,F_{\boldsymbol{\kappa}}=\frac{2\alpha_{\boldsymbol{\kappa}}\beta_{\boldsymbol{\kappa}}}{\alpha_{\boldsymbol{\kappa}}^{2}+\beta_{\boldsymbol{\kappa}}^{2}}.
\end{equation}
Then it is straightforward to show that the mode-resolved modified vacuum is
\begin{equation}
    |\tilde{0}\rangle_{\boldsymbol{\kappa}}=\left(1-\left|s_{\boldsymbol{\kappa}}\right|^{2}\right)^{1/4}e^{-\frac{1}{2}s_{\boldsymbol{\kappa}}a_{\boldsymbol{\kappa}}^{\dagger}a_{\boldsymbol{\kappa}}^{\dagger}}|0\rangle_{\boldsymbol{\kappa}},
    \,\,\,\,\,\,\,\,\,\,\,\,d_{\boldsymbol{\kappa}}|\tilde{0}\rangle_{\boldsymbol{\kappa}}=0,
\end{equation}
which identifies $F_{\boldsymbol{\kappa}}$ as the mode-resolved vacuum fidelity,
\begin{equation}
    F_{\boldsymbol{\kappa}}=\left|\langle0|\tilde{0}\rangle_{\boldsymbol{\kappa}}\right|^{2}.
\end{equation}
If the change made to the system is sufficiently small, one may approximate the resulting fidelity,
\begin{equation}
    F_{\boldsymbol{\kappa}}\approx1-\frac{1}{2}\left(\frac{\beta_{\boldsymbol{\kappa}}-\alpha_{\boldsymbol{\kappa}}}{\alpha_{\boldsymbol{\kappa}}}\right)^{2},\label{eq:fidleityexpansionapp}
\end{equation}
leading to the mode-resolve fidelity susceptibility with respect to some parameter change $\lambda$,
\begin{equation}
    \chi_{F_{\boldsymbol{\kappa}}}
    =
    \left(
    \frac{\partial_\lambda \alpha_{\boldsymbol{\kappa}}}{\alpha_{\boldsymbol{\kappa}}}
    \right)^2.
\end{equation}

In the $d_{\boldsymbol{\kappa}}$-diagonal instantiation, there exists an anomalous two-boson term in the language of the original $a_{\boldsymbol{\kappa}}$ bosons,
\[
{z^{\rm anom.}_{\boldsymbol{\kappa}}}\left(a_{\boldsymbol{\kappa}}^2+{\rm h.c.}\right),
\]
where
\begin{equation}
    z^{\rm anom.}_{\boldsymbol{\kappa}} = {\cal E}_{\boldsymbol{\kappa}}^{\left(d\right)}\frac{s_{\boldsymbol{\kappa}}}{F_{\boldsymbol{\kappa}}^2},
\end{equation}
where ${\cal E}_{\boldsymbol{\kappa}}^{\left(d\right)}$ is the energy spectrum of the $d_{\boldsymbol{\kappa}}$-diagonal system.
Using the fact that $\left|s_{\boldsymbol{\kappa}}\right|=\sqrt{1-F_{\boldsymbol{\kappa}}^2}$, and the small-difference expansion Eq.~\eqref{eq:fidleityexpansionapp}, we obtain the parametric susceptibility,
\begin{equation}
    \left|\partial_\lambda  z^{\rm anom.}_{\boldsymbol{\kappa}}\right| = 
    {\cal E}_{\boldsymbol{\kappa}} \sqrt{\chi_{F_{\boldsymbol{\kappa}}}}
    ={\cal E}_{\boldsymbol{\kappa}}\left|\frac{\partial_\lambda \alpha_{\boldsymbol{\kappa}}}{\alpha_{\boldsymbol{\kappa}}}\right|.
\end{equation}

For the zero mode, we can calculate (and eventually approximate),
\begin{equation}
    \frac{\partial_\lambda \alpha_{\boldsymbol{0}}}{\alpha_{\boldsymbol{0}}}
    =
    \frac{1}{4}\frac{{\cal E}_{\boldsymbol{0}}^2-J^2}{{\cal E}_{\boldsymbol{0}}^2}\partial_\lambda\left\{\log\frac{J}{E_Z}\right\}
    \approx \frac{1}{4}\partial_\lambda\left\{\log\frac{J}{E_Z}\right\}.
\end{equation}
Using the expressions we have analytically derived in previous sections, the magnitude of the anomalous term for an amplitude change in the interlayer distance $\Delta d$ can be well approximated by
\begin{equation}
    z^{\rm anom.}_{\boldsymbol{0}}/{\cal E}_{\boldsymbol{0}} \approx -\frac{\Delta d}{d}
    \times\frac{d/\xi+2}{4}.
\end{equation}

\section{Coupling the collective modes to the waveguide}
Let us begin with the quantized Hamiltonian of a transmission line of length $L$, diagonalized in terms of its eigenmodes ${\hat b}_k$ with momentum $k$.
These are bosonic annihilation operators satisfying
$\left[{\hat b}_k,{\hat b}_{k'}^\dagger\right] = \delta_{kk'}$.
The mode Hamiltonian (which is the bath relative to the bilayer correlated system) can be written as,
\begin{equation}
    H_b = \sum_k \hbar\omega_k\left({\hat b}^\dagger_k{\hat b}_k + \frac{1}{2}\right),
\end{equation}
and we assume a linear dispersion of these modes with group velocity $v_g$, i.e., $\omega_k=v_g \left|k\right|$.

The above form of the Hamiltonian may be obtained by quantization of the classical eigenmodes of the transmission line.
One begins with the \textit{classical} Hamiltonian
\begin{equation}
    h_{\rm TL}=\int dx \left[
    \frac{1}{2c} Q^2 + \frac{1}{2\ell} \left(\partial_x\upsilon\right)^2
    \right],
\end{equation}
where the charge density $Q\left(x,t\right)$ is conjugate to the variable $\upsilon\equiv\int_{-\infty}^t dt' V\left(x,t'\right)$, and $V$ is the local voltage in the transmission line.
The line capacitance and inductance per unit length are captured by $c$ and $\ell$, respectively.
One may then relate the voltage quantum operator at the origin ($x=0$) to the bath operators in a straightforward manner~\cite{QAMP_RMP_RevModPhys.82.1155},
\begin{equation}
    \hat{V}\left(x=0\right)=\frac{1}{\sqrt{L}}\sum_{k}\sqrt{\frac{Z_{0}v_{g}\hbar\omega_{k}}{2}}\left(\hat{b}_{k}+\hat{b}_{k}^{\dagger}\right). 
\end{equation}
We employed here the standard relations $v_g=1/\sqrt{\ell c}$ and $Z_0=\sqrt{\ell/c}$, where $Z_0$ is the characteristic line impedance.

To elucidate the coupling of the QHDL system to transmission line modes, we must first understand the physical nature of the low-energy collective excitations derived above.
Namely, for each mode $\boldsymbol{\kappa}$, the two fluctuation quadratures represent (textured) charge polarization between the layers (corresponding to $\boldsymbol{\varphi}_{\boldsymbol{\kappa}}$) and interlayer coherence phase gradients (corresponding to $\boldsymbol{\pi}_{\boldsymbol{\kappa}}$).
The latter, in turn, give rise to counter-flowing currents on the two layers, via a Josephson-like relation.

The coupling arises from the interaction of the interlayer dipole moments with the electric field carried by the transmission line, and magnetic moments (generated by the currents) to the magnetic field.
Our picture is greatly simplified by assuming that the size of the QHDL is much smaller than the photonic wavelengths we are interested in.
This is reasonable because the wavelengths for radiation around 100 GHz -- 1 THz are 300--3000 $\mu$m, while the QHDL systems we consider here rarely exceed a size of $O\left(10\right)$ $\mu$m.
As such, we may approximate the coupling to ${\boldsymbol{\kappa}}\neq 0$ modes as negligible.
Thus, the dominant coupling is the capacitive coupling to the fluctuating dipole moment of the $\boldsymbol{\kappa}=0$ mode (with $h_{\rm TL}$ the height of the microstrip transmission line),
\begin{align}
    H_{\rm int} &\approx 
    -\int d{\bf x}\, {\bf{p}}\cdot {\bf{E}}\nonumber\\
    &\approx \frac{ed}{h_{\rm TL}}\hat{V}\left(x=0\right){\boldsymbol{\varphi}}_{\boldsymbol{0}}\nonumber\\
    &=\frac{ed}{h_{\rm TL}}\frac{1}{\sqrt{L}}\sum_{k}\sqrt{\frac{Z_{0}v_{g}\hbar\omega_{k}}{2}}\left(\hat{b}_{k}+\hat{b}_{k}^{\dagger}\right){\boldsymbol{\varphi}}_{\boldsymbol{0}}\nonumber\\
    &=\sum_{k}\lambda_{k}\left(a_{\boldsymbol{0}}+a_{\boldsymbol{0}}^{\dagger}\right)\left(\hat{b}_{k}+\hat{b}_{k}^{\dagger}\right)\nonumber\\
    &\approx \sum_{k}\lambda_{k}\left(\hat{b}_{k}^{\dagger}a_{\boldsymbol{0}}+a_{\boldsymbol{0}}^{\dagger}\hat{b}_k\right),
\end{align}
where in the last line we have made the rotating-wave approximation, neglecting terms that oscillate rapidly (relative to the central ${\cal E}_{\boldsymbol{0}}$ frequency), and the coupling to the $k$ mode is
\[
\lambda_{k}=\sqrt{\frac{\pi}{2}}\sqrt{\frac{Z_{0}}{R_{Q}}}\frac{d}{D_{{\rm TL}}}\frac{1}{\sqrt{kL}}\alpha_{\boldsymbol{0}}\hbar\omega_{k}.
\]

The expressions above determine the coupling between the lowest-lying collective mode in the QHDL system and the propagating modes in the transmission line.

\section{Quantum optics calculations}
We follow standard input-output theory~\cite{IO_cavities_yurke_PhysRevA.29.408,IO_Q_network_theory_yurke_PhysRevA.29.1419,Quantum_Optics_book_Millburn_Walls2008quantum}, which is used to describe the dynamics of a driven cavity coupled to external modes.
In our case, the cavity is the QHDL system and its low-energy description, consisting of the collective bosonic modes.
The external modes are the photons propagating in the nearby transmission line.

Let us begin by continuing the discussion from the previous Section, defining interaction picture input and output modes~\cite{QAMP_RMP_RevModPhys.82.1155} from the transmission line ``bath'' to the ``cavity'' QHDL,
\begin{equation}
    \begin{pmatrix}b_{R}^{{\rm in}}\\
b_{L}^{{\rm in}}
\end{pmatrix}=\frac{1}{\sqrt{2\pi\nu_{{\rm ph}}}}\begin{pmatrix}\sum_{k>0}\\
\sum_{k<0}
\end{pmatrix}e^{-i\omega_{k}\left(t-t_{-\infty}\right)}\hat{b}_{k}\left(t_{-\infty}\right),
\end{equation}
\begin{equation}
    \begin{pmatrix}b_{R}^{{\rm out}}\\
b_{L}^{{\rm out}}
\end{pmatrix}=\frac{1}{\sqrt{2\pi\nu_{{\rm ph}}}}\begin{pmatrix}\sum_{k>0}\\
\sum_{k<0}
\end{pmatrix}e^{-i\omega_{k}\left(t-t_{\infty}\right)}\hat{b}_{k}\left(t_{\infty}\right).
\end{equation}
Here $t_{-\infty}$ is some distant time in the past before any propagating photons reached the cavity, $t_{\infty}$ is similarly a time in the future long after the input interacted with the cavity, and $\nu_{{\rm ph}}=\frac{L}{\pi v_g}$ is the photonic density of states in the bath.
By approximating the coupling $\lambda_k$ as constant across the small frequency range around ${\cal E}_{\boldsymbol{0}}$, we may obtain a Fermi golden rule expression for the relevant coupling between the cavity mode and the bath,
\begin{equation}
    \gamma=2\pi \lambda_{\boldsymbol{0}}^2\nu_{\rm ph},
\end{equation}
where $\lambda_{\boldsymbol{0}}\equiv \sqrt{\frac{\pi}{2}}\sqrt{\frac{Z_{0}}{R_{Q}}}\frac{d}{h_{{\rm TL}}}\frac{1}{\sqrt{kL}}\alpha_{\boldsymbol{0}}\hbar{\cal E}_{\boldsymbol{0}}$.
Finally, the expression for the effective cavity mode-bath coupling is
\[
\gamma=\pi\frac{Z_{0}}{R_{Q}}\left(\frac{d}{h_{{\rm TL}}}\right)^{2}\alpha_{\boldsymbol{0}}^{2}{\cal E}_{\boldsymbol{0}}.
\]

We now turn to analyzing the equations of motion of the coupled system.
It is useful to begin by defining an $N$-vector of cavity modes, with $N$ the total number of modes.
In $H_0$ the index $\lambda$ runs over $1,...,N$.
\begin{equation}
    {\bf a}=\left(a_1,...,a_\lambda,...,a_N\right)^T.
\end{equation}
These modes are weakly coupled to a one-dimensional transmission line, comprised of right- and left-moving bosonic modes $b_{R/L}^{\rm in/out}$.
The superscript ${\rm in/out}$ distinguishes input and output modes, which propagate freely before and after impinging on the cavity, respectively~\cite{IO_cavities_yurke_PhysRevA.29.408,IO_Q_network_theory_yurke_PhysRevA.29.1419,Quantum_Optics_book_Millburn_Walls2008quantum}.
One expects the coupling to both chiralities to be the same in the generic case, but for generality let us label the coupling strength of the $\lambda$ cavity mode to the $\tau$ chirality mode $\sqrt{\gamma_{\lambda,\tau}}$.
Define the $N$-vectors
\begin{equation}
    {\bf g}_\tau =\left(\sqrt{\gamma_{1,\tau}},....,\sqrt{\gamma_{N,\tau}}\right)^T,
\end{equation}
from which we will construct the $N\times2$ matrix (extending this construction to an arbitrary number of ports is straightforward),
\begin{equation}
    \hat{\bf{g}}=\begin{pmatrix}\\
\\
{\bf g}_{R} & {\bf g}_{L}\\
\\
\\
\end{pmatrix}.
\end{equation}

Defining the vector $
    {\bf b}^{\rm in}=\begin{pmatrix}b_{R}^{{\rm in}}\\
b_{L}^{{\rm in}}
\end{pmatrix}
$, one may derive a simplified equation of motion for the cavity modes (see Ref.~\cite{QAMP_RMP_RevModPhys.82.1155}),
\begin{equation}
    \dot{\bf a} = i\left[H_{\rm sys},{\bf a}\right] -\frac{1}{2}\hat{\bf{g}}\hat{\bf{g}}^T{\bf a}-\hat{\bf{g}}{\bf b}^{\rm in}. \label{eq:appEOMin}
\end{equation}
Notice that $\bf a$ and ${\bf b}^{\rm in/out}$ are vectors of different dimensions.
As a reminder, $H_{\rm sys}$ is the bosonic Hamiltonian describing the decoupled cavity modes.
A similar equation is obtained involving the output modes alone,
\begin{equation}
    \dot{\bf a} = i\left[H_{\rm sys},{\bf a}\right] +\frac{1}{2}\hat{\bf{g}}\hat{\bf{g}}^T{\bf a}-\hat{\bf{g}}{\bf b}^{\rm out},
\end{equation}
The input-output relation then follows:
\begin{equation}
    {\bf b}^{\rm out}={\bf b}^{\rm in}+\hat{\bf{g}}^T{\bf a}.\label{eq:appbin_bout}
\end{equation}
It is convenient to define 
$\hat{\bf{M}} = \frac{1}{2}\hat{\bf{g}}\hat{\bf{g}}^T+...$, where $(...)$ captures possible intrinsic cavity mode losses, to re-write Eq.~\eqref{eq:appEOMin} as
\begin{equation}
    \dot{\bf a} = i\left[H_{\rm sys},{\bf a}\right] -\hat{\bf M}{\bf a}-\hat{\bf{g}}{\bf b}^{\rm in}. \label{eq:appEOM}
\end{equation}
Eqs.~\eqref{eq:appEOM} and~\eqref{eq:appbin_bout} are the ingredients one needs to describe the dynamics of interest.
Specifically, we will integrate out the cavity $a$ modes to obtain a relation between the output and input transmission line $b$ modes.

\subsection{Parametrically driven cavity}

Considering the specific time-dependent form of the modulated $H_{\rm sys}\left(t\right)$, i.e., with driven two-boson terms,
we need to consider the following approximate Langevin equation,
\begin{equation}
    \dot{{\bf a}}=\left(-i{\cal \hat{E}}-\hat{{\bf M}}\right){\bf a}+\hat{{\bf Z}}e^{-i\Omega t}{\bf a}^{\dagger}-\hat{{\bf g}}{\bf b}^{{\rm in}}.
\end{equation}
Here ${\cal \hat E}={\rm diag}\left(\omega_1,...,\omega_N\right)$, and $\hat{{\bf Z}}$ is a $N\times N$ matrix that couples two-boson terms between different cavity modes, e.g., $z_{ij}a_i^\dagger a_j^\dagger$.
It is instructive to consider the equation of motion of a single driven cavity mode, decoupled from the transmission line,
\begin{equation}
    \dot{a}=\left(-i{\cal E}_0-\Gamma\right)a+ze^{-i\Omega t}a^\dagger,
\end{equation}
where ${\cal E}_0$ is the mode energy, $\Gamma$ is some intrinsic damping, and $z$ is the complex amplitude of parametric driving.
Moving to a rotating frame with frequency $\Omega/2$, we may re-write this equation as
\begin{equation}
    \frac{d}{dt}A=\begin{pmatrix}-i\delta\Omega-\Gamma & \left|z\right|e^{i\theta}\\
\left|z\right|e^{-i\theta} & i\delta\Omega-\Gamma
\end{pmatrix}A,
\end{equation}
with $A=\begin{pmatrix}ae^{\frac{i\Omega t}{2}}\\
a^{\dagger}e^{-\frac{i\Omega t}{2}}
\end{pmatrix}$, the detuning $\delta\Omega={\cal E}_0-\frac{\Omega}{2}$, and $\theta$ the phase of $z$.
This linear system can be solved in a straightforward fashion.
Define $\zeta=\sqrt{\left|z\right|^{2}-\delta\Omega^{2}}$, where $\pm\zeta$ are the eigenvalues of the dissipationless part of $A$.
Then we find
\begin{equation}
    a\left(t\right)=e^{-\left(\frac{i\Omega}{2}+\Gamma\right)t}\left\{ \left[\cosh\left(\zeta t\right)-\frac{i\delta\Omega}{\zeta}\sinh\left(\zeta t\right)\right]a_{0}+\frac{\left|z\right|e^{i\theta}}{\zeta}\sinh\left(\zeta t\right)a_{0}^{\dagger}\right\}.
\end{equation}
This equation indicates that when $\zeta$ is real, i.e., the detuning does not overwhelm the drive amplitude, one quadrature of $a$ is exponentially growing with time.
More explicitly, on resonance and without dissipation,
\begin{equation}
    a\left(t\right)e^{\frac{i\Omega t}{2}}\pm e^{i\theta}a^{\dagger}\left(t\right)e^{-\frac{i\Omega t}{2}}=e^{\pm\zeta t}\left(a_{0}+e^{i\theta}a_{0}^{\dagger}\right).
\end{equation}
This will be the basis of the amplification and vacuum squeezing ``leaking'' into the coupled transmission line modes.

Let us now return to the case of the coupled cavity.
We employ a Fourier transform, replacing every time-dependent field $x$, with $x\left(t\right)=\int dte^{-i\omega t}x_{\omega}$, and equating frequency by frequency (${ \hat d}\equiv{\cal \hat E}-{\rm diag}\left(\omega,...,\omega\right)$),
\begin{equation}
    \int dt\left[e^{-i\omega t}\left(-i\hat{d}-\hat{{\bf M}}\right){\bf a}_{\omega}+e^{-i\left(\Omega-\omega\right)t}\hat{{\bf Z}}{\bf a}_{\omega}^{\dagger}-e^{-i\omega t}\hat{{\bf g}}{\bf b}_{\omega}^{{\rm in}}\right]=0,
\end{equation}
from which one obtains
\begin{equation}
    \left(-i\hat{d}-\hat{{\bf M}}\right){\bf a}_{\omega}+\hat{{\bf Z}}{\bf a}_{\Omega-\omega}^{\dagger}-\hat{{\bf g}}{\bf b}_{\omega}^{{\rm in}}=0.
\end{equation}
Let us make two consecutive manipulations on the above equation.
First, we take the complex-conjugate version,
\begin{equation}
    \left(i\hat{d}-\hat{{\bf M}}\right){\bf a}_{\omega}^{\dagger}+\hat{{\bf Z}}^{\dagger}{\bf a}_{\Omega-\omega}-\hat{{\bf g}}{\bf b}_{\omega}^{{\rm in}\dagger}=0.
\end{equation}
Then, we mirror the frequencies around the drive $\omega\to\Omega-\omega$, and isolate,
\begin{equation}
    \left(i\hat{\bar{d}}-\hat{{\bf M}}\right){\bf a}_{\Omega-\omega}^{\dagger}+\hat{{\bf Z}}^{\dagger}{\bf a}_{\omega}-\hat{{\bf g}}{\bf b}_{\Omega-\omega}^{{\rm in}\dagger}=0.
\end{equation}
where $\hat{\bar{d}}={\cal \hat{E}}-{\rm diag}\left(\Omega-\omega,...,\Omega-\omega\right)$.
Let us write our two Langevin equations in a matrix form,
\begin{equation}
    \begin{pmatrix}-i\hat{d}-\hat{{\bf M}} & \hat{{\bf Z}}\\
\hat{{\bf Z}}^{\dagger} & i\hat{\bar{d}}-\hat{{\bf M}}
\end{pmatrix}\begin{pmatrix}{\bf a}_{\omega}\\
{\bf a}_{\Omega-\omega}^{\dagger}
\end{pmatrix}=\hat{{\bf g}}\begin{pmatrix}1\\
 & 1
\end{pmatrix}\begin{pmatrix}{\bf b}_{\omega}^{{\rm in}}\\
{\bf b}_{\Omega-\omega}^{{\rm in}\dagger}
\end{pmatrix}.\label{eq:langevin}
\end{equation}
The relation between input and output modes (written again in this matrix form) is once more,
\begin{equation}
    \begin{pmatrix}{\bf b}_{\omega}^{{\rm out}}\\
{\bf b}_{\Omega-\omega}^{{\rm out}\dagger}
\end{pmatrix}=\begin{pmatrix}{\bf b}_{\omega}^{{\rm in}}\\
{\bf b}_{\Omega-\omega}^{{\rm in}\dagger}
\end{pmatrix}+\hat{{\bf g}}^{T}\begin{pmatrix}{\bf a}_{\omega}\\
{\bf a}_{\Omega-\omega}^{\dagger}
\end{pmatrix}.
\end{equation}
We now invert the relation in Eq.~\eqref{eq:langevin} to integrate the cavity modes out completely ($\hat{\delta}={\rm diag}\left(\frac{\Omega}{2}-\omega,...,\frac{\Omega}{2}-\omega\right)$),
\begin{align}
    \begin{pmatrix}{\bf b}_{\omega}^{{\rm out}}\\
{\bf b}_{\Omega-\omega}^{{\rm out}\dagger}
\end{pmatrix}
&=
\left[\begin{pmatrix}1\\
 & 1
\end{pmatrix}+\hat{{\bf g}}^{T}\begin{pmatrix}-i\hat{d}-\hat{{\bf M}} & \hat{{\bf Z}}\\
\hat{{\bf Z}}^{\dagger} & i\hat{\bar{d}}-\hat{{\bf M}}
\end{pmatrix}^{-1}\hat{{\bf g}}\right]\begin{pmatrix}{\bf b}_{\omega}^{{\rm in}}\\
{\bf b}_{\Omega-\omega}^{{\rm in}\dagger}
\end{pmatrix}\nonumber\\
&=
\left[\begin{pmatrix}1\\
 & 1
\end{pmatrix}+\hat{{\bf g}}^{T}\left(\left[-i\hat{d}-\hat{{\bf M}}\right]\left[i\hat{\bar{d}}-\hat{{\bf M}}\right]-\hat{{\bf Z}}\hat{{\bf Z}}^{\dagger}\right)^{-1}\begin{pmatrix}i\hat{\bar{d}}-\hat{{\bf M}} & -\hat{{\bf Z}}\\
-\hat{{\bf Z}}^{\dagger} & -i\hat{d}-\hat{{\bf M}}
\end{pmatrix}\hat{{\bf g}}\right]\begin{pmatrix}{\bf b}_{\omega}^{{\rm in}}\\
{\bf b}_{\Omega-\omega}^{{\rm in}\dagger}
\end{pmatrix}\nonumber\\
&=
\left[\begin{pmatrix}1\\
 & 1
\end{pmatrix}+\hat{{\bf g}}^{T}\left[\left(i\hat{\delta}+\hat{{\bf M}}\right)^{2}+\left({\cal \hat{E}}-\frac{\Omega}{2}\right)^{2}-\hat{{\bf Z}}\hat{{\bf Z}}^{\dagger}\right]^{-1}\begin{pmatrix}i\hat{\bar{d}}-\hat{{\bf M}} & -\hat{{\bf Z}}\\
-\hat{{\bf Z}}^{\dagger} & -i\hat{d}-\hat{{\bf M}}
\end{pmatrix}\hat{{\bf g}}\right]\begin{pmatrix}{\bf b}_{\omega}^{{\rm in}}\\
{\bf b}_{\Omega-\omega}^{{\rm in}\dagger}
\end{pmatrix}.
\end{align}

\subsection{Single mode results}
Let us begin simplifying the above result.
First, we assume that the coupling to left and right moving modes in the transmission line is equal in strength, i.e., $\sqrt{\gamma_{R,\tau}}=\sqrt{\gamma_{L,\tau}}\equiv\sqrt{\gamma_{\tau}}$.
Thus, only the symmetric combination of chiral modes couples to the cavity, which we define as
\begin{equation}
    b^{\rm in/out}\equiv\frac{1}{\sqrt{2}}\left(b^{\rm in/out}_R+b^{\rm in/out}_L\right).
\end{equation}
The matrix $\hat{\bf g}$ can thus be replaced by a single N vector,
\begin{equation}
    \hat{\bf g}\to \left(\sqrt{2\gamma_{1}},....,\sqrt{2\gamma_{N}}\right)^T,
\end{equation} 
making the cavity an effectively single-port system.
Notice the additional $\sqrt{2}$ factor picked up as compared to the coupling to the individual chiral modes.

Next, we specialize for the case where one cavity mode is dominantly coupled to the transmission line, i.e., $\gamma_1\gg\gamma_\lambda$ for all $\gamma>1$.
For this particular mode, with energy $\cal E$, we define
\[d={\cal E-\omega},\,\,\,\,\bar{d}={\cal E}-\left(\Omega-\omega\right),\,\,\,\delta=\frac{\Omega}{2}-\omega,\]
and employ the useful relation,
\[
\left(i\delta+M\right)^{2}+\left({\cal E}-\frac{\Omega}{2}\right)^{2}=\left(M+id\right)\left(M-i\bar{d}\right)
\]
to obtain the scattering relation
\begin{equation}
    b_{\omega}^{{\rm out}}=S\left(\omega\right)b_{\omega}^{{\rm in}}+Q\left(\omega\right)b_{\Omega-\omega}^{{\rm in}\dagger},\label{eq:scatteringrelationapp}
\end{equation}
where
\begin{equation}
    S\left(\omega\right)=1-\frac{2\gamma\left(M-i\bar{d}\right)}{\left(M+id\right)\left(M-i\bar{d}\right)-\left|z\right|^{2}},
\end{equation}
\begin{equation}
    Q\left(\omega\right)=-\frac{2\gamma z}{\left(M+id\right)\left(M-i\bar{d}\right)-\left|z\right|^{2}}.
\end{equation}

Henceforth, let us approximately neglect the intrinsic losses of the cavity mode (as compared with the coupling to the transmission line modes), allowing us to replace $M\to\gamma$.
Let us define
\begin{equation}
    {\cal G}\left(\omega\right)=\left|S\left(\omega\right)\right|^2,
\,\,\,\,\,
{\cal N}\left(\omega\right)=\left|Q\left(\omega\right)\right|^2,
\end{equation}
where we note ${\cal G}\left(\omega\right)={\cal G}\left(\Omega-\omega\right)$, ${\cal N}\left(\omega\right)={\cal N}\left(\Omega-\omega\right)$, and importantly,
\begin{equation}
    {\cal G}\left(\omega\right)={\cal N}\left(\omega\right)+1,
\end{equation}
\begin{equation}
    {\cal N}\left(\omega\right)=
    \frac{4\gamma^{2}\left|z\right|^{2}}{\left(\gamma^{2}+d^{2}\right)\left(\gamma^{2}+\bar{d}^{2}\right)-2\left|z\right|^{2}\left(\gamma^{2}+d\bar{d}\right)+\left|z\right|^{4}}.
\end{equation}
By defining the input/output photon numbers
$n_{\omega}^{{\rm in/out}}=\left(b_{\omega}^{{\rm {\rm in/out}}}\right)^{\dagger}b_{\omega}^{{\rm {\rm in/out}}}$,
we find
\begin{align}
    n_{\omega}^{{\rm out}}	&={\cal G}\left(\omega\right)n_{\omega}^{{\rm in}}+{\cal N}\left(\omega\right)\left(1+n_{\Omega-\omega}^{{\rm in}}\right)+\tilde{N_{\omega}}\nonumber\\
	&=n_{\omega}^{{\rm in}}+{\cal N}\left(\omega\right)\left(n_{\omega}^{{\rm in}}+n_{\Omega-\omega}^{{\rm in}}+1\right)+\tilde{N_{\omega}},
\end{align}
with the anomalous input part $\tilde{N_{\omega}}=S\left(\omega\right)Q^{*}\left(\omega\right)b_{\Omega-\omega}^{{\rm in}}b_{\omega}^{{\rm in}}+{\rm h.c.}$
It is instructive to further inspect
\begin{align}
    b_{\omega}^{{\rm out}}b_{\Omega-\omega}^{{\rm out}}	&=S\left(\omega\right)Q\left(\Omega-\omega\right)
	\nonumber\\&+S\left(\omega\right)Q\left(\Omega-\omega\right)n_{\omega}^{{\rm in}}+Q\left(\omega\right)S\left(\Omega-\omega\right)n_{\Omega-\omega}^{{\rm in}}+S\left(\omega\right)S\left(\Omega-\omega\right)b_{\omega}^{{\rm in}}b_{\Omega-\omega}^{{\rm in}}+{\cal N}\left(\omega\right)b_{\Omega-\omega}^{{\rm in}\dagger}b_{\omega}^{{\rm in}\dagger}.
\end{align}

Let us specifically consider  the scenario of a vacuum input state, i.e., no photons impinging on the cavity,
\begin{equation}
    \left\langle n_{\omega}^{{\rm out}} \right \rangle_{\rm vac}=\left\langle n_{\Omega-\omega}^{{\rm out}} \right \rangle_{\rm vac}={\cal N}\left(\omega\right),\label{eq:vacbapp}
\end{equation}
\begin{equation}
    \left|\left\langle b_{\omega}^{{\rm out}}b_{\Omega-\omega}^{{\rm out}} \right \rangle_{\rm vac}\right|^2={\cal G}\left(\omega\right){\cal N}\left(\omega\right)=
    \left\langle n_{\omega}^{{\rm out}} \right \rangle_{\rm vac}\left[\left\langle n_{\omega}^{{\rm out}} \right \rangle_{\rm vac}+1\right],\label{eq:bapp}
\end{equation}
Taken together, Eqs.~\eqref{eq:vacbapp} and ~\eqref{eq:bapp} allow us to exactly identify the output state in the transmission line.
To understand how, consider the output state $ |{\rm Out}\rangle$, and consider two additional wavefunctions denoted as
${\mathbb u}=b^{\rm out}_\omega |{\rm Out}\rangle$,
${\mathbb v}=b^{{\rm out}\dagger}_{\Omega-\omega} |{\rm Out}\rangle$.
Using the Cauchy-Schwarz inequality,
\begin{equation}
    \left|\left\langle
    {\mathbb u},{\mathbb v}\right\rangle\right|^2
    =
    \left|\left\langle b_{\omega}^{{\rm out}}b_{\Omega-\omega}^{{\rm out}} \right \rangle_{\rm vac}\right|^2
    \leq
    \left\langle
    b^{{\rm out}\dagger}_\omega b^{\rm out}_\omega
    \right\rangle
    \left\langle
    b^{\rm out}_{\Omega-\omega} b^{{\rm out}\dagger}_{\Omega-\omega} 
    \right\rangle
    =\left\langle n_{\omega}^{{\rm out}} \right \rangle_{\rm vac}\left[\left\langle n_{\omega}^{{\rm out}} \right \rangle_{\rm vac}+1\right].
\end{equation}
Thus, the inequality is exactly \textit{saturated} by $\mathbb u$ and $\mathbb v$.
This saturation only occurs if the two vectors are linearly dependent, or put differently,
\begin{equation}
    \left(b^{{\rm out}}_{\omega}-cb^{{\rm out}\dagger}_{\Omega-\omega}\right)|{\rm Out}\rangle=0,\label{eq:appsqueezedcondition}
\end{equation}
with $c$ some complex number.
Eq.~\eqref{eq:appsqueezedcondition} describes precisely a two-frequency squeezed vacuum state.
Employing the scattering relation from Eq.~\eqref{eq:scatteringrelationapp}, one can thus write the output wavefunction as a product over these two-mode squeezing operators acting on the waveguide vacuum state,
\begin{equation}
    |{\rm Out}\rangle =\left[\prod_\omega 
    {\cal G}\left(\omega\right)^{-\frac{1}{4}}
    e^{\frac{1}{2}
    \frac{Q\left(\omega\right)}{S\left(\omega\right)}
    b_\omega ^\dagger b_{\Omega-\omega}^\dagger}
    \right]|{\rm Vac}\rangle.\label{eq:suppoutputstate}
\end{equation}
This state can be readily verified to give rise to the correlations in Eqs.~\eqref{eq:vacbapp} and ~\eqref{eq:bapp} above.

he state above exhibits nontrivial entanglement between mode (frequency) pairs.
The entanglement can be quantified in a convenient manner by the \textit{logarithmic negativity}, which is a reliable entanglement monotone~\cite{Vidal_entanglement_negativity_OG_PhysRevA.65.032314}.
Consider the density matrix corresponding to the output state,
$\rho_{\rm out}=\left|{\rm Out}\rangle\langle{\rm Out}\right|$.
The logarithmic negativity is defined by the trace norm of the partial transpose of  $\rho_{\rm out}$ with respect to, e.g., all modes with frequency above $\Omega/2$,
\begin{equation}
    E_N = \log_2 \left\Vert \rho_{\rm out} ^{T\left\{\omega>\Omega/2\right\}} \right\Vert.
\end{equation}
Given the separability to independent mode pairs implied in Eq.~\eqref{eq:suppoutputstate}, $E_N$ is comprised of a sum over all mode pairs and their partial transpose, i.e.,
$E_N=\sum_{\omega<\Omega/2} E_N\left(\omega\right)$, with the frequency resolved logarithmic negativity,
\begin{equation}
    E_N\left(\omega\right) = \log_2 \left\Vert \rho_{\omega,\Omega-\omega} ^{T\left\{\Omega-\omega\right\}} \right\Vert,
\end{equation}
\begin{equation}
    \rho_{\omega,\Omega-\omega}=\left(1-\left|\frac{Q\left(\omega\right)}{S\left(\omega\right)}\right|^2\right)
    \sum_{n,m}
    \left(\frac{Q\left(\omega\right)}{S\left(\omega\right)}\right)^n
    \left(\frac{Q^*\left(\omega\right)}{S^*\left(\omega\right)}\right)^m
    \left|n,n
    \rangle
    \langle m,m
    \right|,
\end{equation}
and $|n,m\rangle=\frac{1}{n!m!}\left(b^\dagger_\omega\right)^n\left(b^\dagger_{\Omega-\omega}\right)^m|{\rm Vac}\rangle$.
The partial transpose is thus carried out simply by,
\begin{equation}
    \rho_{\omega,\Omega-\omega} ^{T\left\{\Omega-\omega\right\}} = 
    \left(1-\left|\frac{Q\left(\omega\right)}{S\left(\omega\right)}\right|^2\right)
    \sum_{n,m}
    \left(\frac{Q\left(\omega\right)}{S\left(\omega\right)}\right)^n
    \left(\frac{Q^*\left(\omega\right)}{S^*\left(\omega\right)}\right)^m
    \left|n,m
    \rangle
    \langle m,n
    \right|.
\end{equation}
One can then calculate
\[
\left(\rho_{\omega,\Omega-\omega}^{T\left\{ \Omega-\omega\right\} }\right)^{\dagger}\rho_{\omega,\Omega-\omega}^{T\left\{ \Omega-\omega\right\} }=\left(1-\left|\frac{Q\left(\omega\right)}{S\left(\omega\right)}\right|^{2}\right)^{2}\sum_{n,m}\left|\frac{Q\left(\omega\right)}{S\left(\omega\right)}\right|^{2m+2n}\left|m,n\rangle\langle m,n\right|,
\]
which is diagonal and thus we find
\begin{align}
    \left\Vert \rho_{\omega,\Omega-\omega} ^{T\left\{\Omega-\omega\right\}} \right\Vert
    &={\rm Tr}\sqrt{\left(\rho_{\omega,\Omega-\omega}^{T\left\{ \Omega-\omega\right\} }\right)^{\dagger}\rho_{\omega,\Omega-\omega}^{T\left\{ \Omega-\omega\right\} }}
    \nonumber\\
    &=\left(1-\left|\frac{Q\left(\omega\right)}{S\left(\omega\right)}\right|^{2}\right)\sum_{n,m}
    \left|\frac{Q\left(\omega\right)}{S\left(\omega\right)}\right|^{n+m}
    \nonumber\\
    &=\left(1-\left|\frac{Q\left(\omega\right)}{S\left(\omega\right)}\right|^{2}\right)
    \left(\frac{1}{1-\left|\frac{Q\left(\omega\right)}{S\left(\omega\right)}\right|}\right)^2
    \nonumber\\
    &=\frac{1+\left|\frac{Q\left(\omega\right)}{S\left(\omega\right)}\right|}{1-\left|\frac{Q\left(\omega\right)}{S\left(\omega\right)}\right|}.
\end{align}
Finally, the mode-resolve logarithmic negativity is
\begin{equation}
    E_N\left(\omega\right)=\frac{2}{\log2} \tanh^{-1}\left|\frac{Q\left(\omega\right)}{S\left(\omega\right)}\right|.
\end{equation}

\subsection{Left/Right results}
Going back to the language of right and left moving photons coupled to the cavity, we can transform
\begin{equation}
    b_R^{\rm out}=\frac{1}{\sqrt{2}}\left(b^{\rm out}+\bar{b}^{\rm out}\right),
    \,\,\,\,\,\,
    b_L^{\rm out}=\frac{1}{\sqrt{2}}\left(b^{\rm out}-\bar{b}^{\rm out}\right),
\end{equation}
where we used the antisymmetric combination $\bar{b}$, which decouples from the effective cavity,
\begin{equation}
    \bar{b}^{\rm out}=\bar{b}^{\rm in}=
    \frac{1}{\sqrt{2}}\left(b^{\rm in}_R-b^{\rm in}_L\right).
\end{equation}
We can thus write the scattering equations in terms of the chiral photons,
\begin{equation}
    b_{\omega R}^{{\rm out}}=\frac{1}{2}\left\{ \left[S\left(\omega\right)+1\right]b_{\omega R}^{{\rm in}}+\left[S\left(\omega\right)-1\right]b_{\omega L}^{{\rm in}}+Q\left(\omega\right)\left(b_{\Omega-\omega,R}^{{\rm in}\dagger}+b_{\Omega-\omega,L}^{{\rm in}\dagger}\right)\right\} ,
\end{equation}
\begin{equation}
    b_{\omega L}^{{\rm out}}=\frac{1}{2}\left\{ \left[S\left(\omega\right)+1\right]b_{\omega L}^{{\rm in}}+\left[S\left(\omega\right)-1\right]b_{\omega R}^{{\rm in}}+Q\left(\omega\right)\left(b_{\Omega-\omega,R}^{{\rm in}\dagger}+b_{\Omega-\omega,L}^{{\rm in}\dagger}\right)\right\} .
\end{equation}

One may use the above expressions to evaluate output operators, such as
\begin{align}
    b_{\omega R}^{{\rm out}\dagger}b_{\omega R}^{{\rm out}}	&=\frac{1}{4}\left|S\left(\omega\right)+1\right|^{2}b_{\omega R}^{{\rm in}\dagger}b_{\omega R}^{{\rm in}}+\frac{1}{4}\left|S\left(\omega\right)-1\right|^{2}b_{\omega L}^{{\rm in}\dagger}b_{\omega L}^{{\rm in}}\nonumber\\
	&+\frac{1}{4}\left\{ \left[S^{*}\left(\omega\right)+1\right]\left[S\left(\omega\right)-1\right]b_{\omega R}^{{\rm in}\dagger}b_{\omega L}^{{\rm in}}+{\rm h.c.}\right\}\nonumber\\ 
	&+\frac{1}{4}\left\{ Q^{*}\left(\omega\right)\left(b_{\Omega-\omega,R}^{{\rm in}}+b_{\Omega-\omega,L}^{{\rm in}}\right)\left\{ \left[S\left(\omega\right)+1\right]b_{\omega R}^{{\rm in}}+\left[S\left(\omega\right)-1\right]b_{\omega L}^{{\rm in}}\right\} +{\rm h.c.}\right\}\nonumber\\ 
	&+\frac{1}{4}\left|Q\left(\omega\right)\right|^{2}\left(b_{\Omega-\omega,R}^{{\rm in}}+b_{\Omega-\omega,L}^{{\rm in}}\right)\left(b_{\Omega-\omega,R}^{{\rm in}\dagger}+b_{\Omega-\omega,L}^{{\rm in}\dagger}\right).
\end{align}
One particular case of interest would be evaluating the output power in both directions, with probing input power coming exclusively from one chirality, e.g., right-moving bosons.
In such a case, we can calculate,
\begin{equation}
    \left\langle b_{\omega R}^{{\rm out}\dagger}b_{\omega R}^{{\rm out}}\right\rangle _{P_{R}}=\frac{1}{4}\left|S\left(\omega\right)+1\right|^{2}n_{\omega R}^{{\rm in}}+\frac{1}{4}\left|Q\left(\omega\right)\right|^{2}\left(2+n_{\Omega-\omega R}^{{\rm in}}\right),
\end{equation}
\begin{equation}
    \left\langle b_{\omega L}^{{\rm out}\dagger}b_{\omega L}^{{\rm out}}\right\rangle _{P_{R}}=\frac{1}{4}\left|S\left(\omega\right)-1\right|^{2}n_{\omega R}^{{\rm in}}+\frac{1}{4}\left|Q\left(\omega\right)\right|^{2}\left(2+n_{\Omega-\omega R}^{{\rm in}}\right).
\end{equation}

In the absence of any input power, one finds that the added noise or generated photons are launched in both directions equally,
\begin{equation}
    \left\langle b_{\omega R}^{{\rm out}\dagger}b_{\omega R}^{{\rm out}}\right\rangle _{\rm vac}
    =
     \left\langle b_{\omega L}^{{\rm out}\dagger}b_{\omega L}^{{\rm out}}\right\rangle _{\rm vac}
     =\frac{1}{2}{\cal N}\left(\omega\right).\label{eq:RLnoiseapp}
\end{equation}
Eq.~\eqref{eq:RLnoiseapp} does not tell the full story of course, as we already know that the noise is launched specifically in the \textit{symmetric} coherent superposition of right and left movers.

In an experiment, one typically probes the driven system by launching a narrow bandwidth beam centered around frequency $\bar\omega$ with width $\sigma$, e.g., the number of photons in each frequency is given by,
\begin{equation}
    p_{\bar\omega}\left(\omega\right) = \frac{1}{\sqrt{2\pi}\sigma}e^{-\frac{1}{2}\left(\frac{\omega-\bar{\omega}}{\sigma}\right)^2}.
\end{equation}
A measurement is then made of the reflected signal in that same frequency,
\begin{equation}
    S_{11}\left(\bar \omega\right) = \int_{\bar{\omega}-\Delta_\omega}^{\bar{\omega}+\Delta_\omega}d\omega
    \left(
    \frac{1}{4}\left|S\left(\omega\right)-1\right|^{2}p_{\bar\omega}\left(\omega\right)
    +\frac{1}{4}\left|Q\left(\omega\right)\right|^{2}p_{\bar\omega}\left(\Omega-\omega\right)
    \right),\label{eq:S11app}
\end{equation}
and the transmitted signal,
\begin{equation}
    S_{21}\left(\bar \omega\right) = \int_{\bar{\omega}-\Delta_\omega}^{\bar{\omega}+\Delta_\omega}d\omega
    \left(
    \frac{1}{4}\left|S\left(\omega\right)+1\right|^{2}p_{\bar\omega}\left(\omega\right)
    +\frac{1}{4}\left|Q\left(\omega\right)\right|^{2}p_{\bar\omega}\left(\Omega-\omega\right)
    \right),\label{eq:S21app}
\end{equation}
where $2\Delta_{\omega}$ is the window of integration of the measurements around the carrier frequency $\bar\omega$.

\section{Estimating ${\cal E}_{\boldsymbol 0}$}
In order to evaluate ${\cal E}_{\boldsymbol 0}=\sqrt{2J\left(E_Z+J\right)}$, let us begin by estimating the interlayer hybridization of electrons.
We base our estimates on the experiment in Ref.~\cite{tutuc_double_monolayer_graphene_PhysRevLett.129.187701}, where hybridization of order $\sim 1$ $\mu$eV was measured for two (untwisted) graphene layers separated by a $\sim 2$ nm hBN spacer.
Taking the bare interlayer tunneling strength between graphene sheets as $J_0\sim 100$ meV, and assuming the functional dependence of the tunneling strength $J\approx J_0e^{-d/\xi}$, we find $\xi\approx 0.17$ nm.
Thus, with $d\sim1-1.5$ nm we find that $J\sim O\left(0.1\,{\rm meV}\right)$.

next, we estimate $E_Z$ which has the order of magnitude $\sim\frac{e^2}{\epsilon\ell_B}\frac{d}{\ell_B}$, as obtained above.
Using the dielectric constant of hBN $\epsilon\approx4\epsilon_0$, magnetic field of $\sim15$ T, we find $E_Z\sim O\left(3\,{\rm meV}\right)$, we can estimate
\begin{equation}
    {\cal E}_{\boldsymbol 0}\sim O\left(0.5-1\,\,{\rm meV}\right).\label{eq:suppE0estimate}  
\end{equation}
This places the operating frequency of the proposed device at $\sim O\left(0.2\right)$ THz.
We note that the estimate~\eqref{eq:suppE0estimate} is consistent with the empirical observations that (i) the Goldstone mode energies in GaAs double well is of the order of $\sim 0.1$ meV~\cite{QHDL_dispersion_PhysRevLett.87.036803}, and (ii) that energy scales (e.g., transport activation gaps) in graphene-based QHDL are an order of magnitude larger compared to their semiconductor-2DEGs counterparts~\cite{Liu2017_kim_double_blg,JIALi_DEAN_exciton_doublebilayer2017,TDBG_twistaway_zLL_Li2024}.

\end{widetext}

\end{document}